\documentclass[apj,twocolumn,twocolappendix,numberedappendix]{openjournal}

\usepackage{newtxtext,newtxmath,enumitem,multirow}
\usepackage[utf8]{inputenc}
\usepackage[T1]{fontenc}
\usepackage[breaklinks,colorlinks,allcolors=blue,citecolor=blue,urlcolor=blue]{hyperref}
\usepackage{orcidlink}
\usepackage{amsmath}
\usepackage{csquotes}

\pdfoutput=1

\shorttitle{Stellar stream as a way to classify tiniest MW satellites}
\shortauthors{Vladimir, Kravtsov \& Dalal}

\makeatletter
\def\frontmatter@title@below{\vspace*{-2.63\baselineskip}\vspace*{0.25in}}
\makeatother

\begin{document}

\title[]{Stellar streams as a way to classify the tiniest satellites of the Milky Way}

\author{Ze'ev Vladimir$^{1,2,\star}$}
\author{Andrey Kravtsov\,\orcidlink{0000-0003-4307-634X}$^{2,3,4,\dagger}$}
\author{Neal Dalal$^{5}$ \vspace{2mm}}
\affiliation{$^{1}$Department of Astronomy and Steward Observatory, University of Arizona, 933 North Cherry Avenue, Tucson, AZ 85721, USA}
\affiliation{$^{2}$Department of Astronomy \& Astrophysics, The University of Chicago, Chicago, IL 60637, USA}
\affiliation{$^{3}$Kavli Institute for Cosmological Physics, The University of Chicago, Chicago, IL 60637, USA}
\affiliation{$^{4}$Enrico Fermi Institute, The University of Chicago, Chicago, IL 60637, USA}
\affiliation{$^{5}$Perimeter Institute for Theoretical Physics, 31 Caroline Street N., Waterloo, Ontario, N2L 2Y5, Canada}
\thanks{
$^\star$\href{mailto:zvladimir@uchicago.edu}{zvladimir@arizona.edu},
$^\dagger$\href{mailto:kravtsov@uchicago.edu}{kravtsov@uchicago.edu}
}

\begin{abstract}
Compelling classification of the tiniest satellites of the Milky Way, such as the UNIONS1/Ursa Major III (U1/UMaIII) system, has proved to be elusive so far.
We present $N$-body
simulations of the U1/UMaIII as a star cluster,  exploring the impact of stellar and orbit model choices on its required initial mass and evolution. We find that to survive until
the present, the cluster must have started with the mass of 
$\approx 2.6\times10^3-3.4\times10^4\,M_\odot$, nearly all of which now resides in a stellar stream along its
orbit. The required initial mass is higher in models that retain a larger fraction of massive remnants due to their well-known role in accelerating mass loss. The initial size and binary fraction are also important factors: clusters of smaller size ($r_{\rm h,0}\lesssim 1\,\rm pc$) and higher binary fraction require smaller initial mass due to a smaller number of massive remnants. Evolution of the MW potential and inclusion of the Large Magellanic Cloud reduce the required initial mass by another $\approx 30\%$.  Even in the most conservative models, the total stream mass should be $\gtrsim 2600\, M_\odot$ and there should be $\gtrsim 80$ observable stream stars within $\pm 3^\circ$ of the remnant. 
Detecting the stream of the predicted prominence and mass should provide a way to distinguish between cluster and galaxy interpretations of U1/UMaIII and other tiny stellar satellites orbiting near the Milky Way.
\end{abstract}

\keywords{galaxies: dwarf; galaxies: formation; galaxies: structure; galaxies: evolution}

\maketitle

\section{Introduction}\label{sec:intro}

The tiniest galaxies discovered around the Milky Way (MW) over the past decade \citep[e.g.,][]{Simon.2019} are useful probes of the properties of dark matter \citep[e.g.,][]{Nadler.etal.2021,Dalal.Kravtsov.2022} and primordial power spectrum \citep[e.g.,][]{Esteban.etal.2024,Dekker.Kravtsov.2025}. As such, they provide a powerful test for the $\Lambda$CDM structure formation paradigm \citep[see][for a review]{Bullock.etal.2017.review}. 

During the past few years, stellar satellites with as few as $\sim 20-100$ stars and sizes of $\lesssim 10$ pc have been discovered \citep{smithDiscoveryFaintestKnown2024,Cerny.etal.2026,Cerny.etal.2026b}. Stellar satellites with such small sizes have often been assumed to be star clusters, but models of the MW galaxy satellite population indicate that a sizeable fraction of such systems can be galaxies \citep{Manwadkar.Kravtsov.2022,Ahvazi.etal.2025}. 
If some of the discovered small-mass satellites can be proven to be galaxies, they can be extremely useful for dark matter and power spectrum constraints. For example, if the UNIONS1/Ursa Major III system (hereafter U1/UMaIII) containing only $\sim 20$ stars is a galaxy, it can improve the upper bound on the mass of an ultra-light dark matter particle by a factor of $\sim 26$ \citep{May.etal.2025}. 

However, due to their small mass and the small number of bright stars, it proved to be difficult to determine whether the tiniest systems are star clusters or galaxies embedded in dark matter halos using traditional methods, such as measuring velocity dispersion or metallicity spread of stars \citep[e.g.,][]{Cerny.etal.2026,Cerny.etal.2026b}. Although a new approach based on mass segregation was proposed for more massive systems \citep{Baumgardt.etal.2022}, its application to the smallest systems is problematic due to the small number of member stars. The problem of classifying small systems will likely become particularly acute as many more such systems are expected to be discovered with the upcoming data from the LSST, Roman, and Euclid \citep[e.g.,][]{Mutlu_Pakdil.etal.2022,Manwadkar.Kravtsov.2022,Gezari.etal.2022,Tsiane.etal.2025}. 

For observed small-mass satellites that are old and located close enough to the MW to be affected by tides, tidal disruption signatures (or lack thereof) may be a powerful diagnostic. Unlike galaxies, which are protected from tides by their own extended dark matter (sub)halos, star clusters have only their own stellar mass binding them together, and cannot survive for long in strong tidal fields without losing a significant fraction of their stars.

Indeed, recent studies that modeled U1/UMaIII system as a 10 Gyr old star cluster \citep[the approximate estimated age of this system, see][]{smithDiscoveryFaintestKnown2024} found that the system must have lost the vast majority of its initial mass \citep{Errani.etal.2024,devlinReevaluatingUMa3U12025,Rostami_Shirazi.etal.2025}. In particular, \citet{devlinReevaluatingUMa3U12025} and \citet{Rostami_Shirazi.etal.2025} showed that the initial mass of the cluster must have been $\approx 6\times 10^3-10^5\, M_\odot$, with the specific value depending on the assumption about the retained fraction of massive stellar remnants. This can be contrasted with the current stellar mass of $\approx 16^{+6}_{-5}\, M_\odot$ estimated for the U1/UMaIII system \citep{smithDiscoveryFaintestKnown2024}. 

Therefore, as noted by \citet{May.etal.2025}, if old tiny systems like U1/UMaIII were clusters, they each should have left a massive stellar stream along their orbit. Detection of such streams can thus be used to discriminate between star cluster and galaxy interpretations. Indeed, streams of similar mass have been detected in previous surveys: for example, the GD-1 stream detected in Gaia DR2 resulted from the disruption of a cluster of initial mass $\approx 1-2\times 10^4\, M_\odot$ \citep{Webb.Bovy.2019,Gialluca.etal.2021}.  Stream finding is facilitated by knowledge of the orbits of the remnant clusters \citep{Chen.etal.2026}, allowing detection of streams of considerably lower mass than GD-1, such as NGC 4590 or Tucana III.

In this study, we use the specific case of U1/UMaIII to illustrate how prominent the stellar streams are expected to be if the system is a cluster. To this end, we simulate the system as a star cluster under different assumptions about its orbit, evolution of the Milky Way potential, initial mass and size, initial binary fraction, and the stellar evolution model and associated fraction of retained massive remnants. We show that results are consistent with previous simulations with similar choices, but that there is a factor of $\approx 5-6$ uncertainty in the mass of the expected stream related to the choices of parameters listed above.  
We make predictions for the stellar stream in the optimistic (massive stream) and pessimistic (smallest mass stream) cases. Even in the pessimistic case the stream is significant and should be detectable in the current and future survey data, if U1/UMaIII is a cluster. This motivates observational searches of the stream around this object. 

The paper is organized as follows. In \S~\ref{sec:methods} we describe the $N$-body simulations used in this study, present tests, and compare to the previous results of \citet{devlinReevaluatingUMa3U12025}. We present our results in \S~\ref{sec:results} and discuss them in \S~\ref{sec:discussion}. We summarize our results and conclusion in \S~\ref{sec:conclusion}.

\section{Methods}
\label{sec:methods}

\subsection{N-Body Simulations}
\label{sec:nbody_sims}

To carry out $N$-body simulations modeling the evolution of the putative UNIONS I star cluster, we use  the \textsc{PeTar}
(Particle-particle \& Particle-Tree \& wave-propagation integrator) code\footnote{\href{https://github.com/lwang-astro/PeTar}{https://github.com/lwang-astro/PeTar}}
\citep{wangPeTarHighperformanceNbody2020} -- a high-performance parallel direct $N$-body integrator designed for
modeling collisional stellar systems, which includes a comprehensive treatment of two-body encounters, stellar evolution,
and the formation and evolution of compact binary systems. The code is an update on the  \textsc{NBody6++} code \citep{wangNbody6++gpuReadyGravitational2015} and features improvements in computational efficiency, while retaining good accuracy and producing similar results. 
 
\textsc{PeTar} code uses a hybrid algorithmic architecture that combines a fourth-order Hermite integrator with block time-steps for the  direct integration of close particle pairs and small-$N$ subsystems,
a Barnes--Hut tree for the long-range gravitational force evaluation implemented via the \textsc{FDPS} (Framework for Developing Particle Simulators) library \citep{Iawasawa.etal.2016, Namekata.etal.2018}, and the slow-down algorithmic regularization (\textsc{SDAR}) method \citep{wangSlowdownTimetransformedSymplectic2020} for the accurate long-term integration of hierarchical few-body subsystems and hard binaries.

\begin{figure*}
    \centering
    \includegraphics[width=\textwidth]{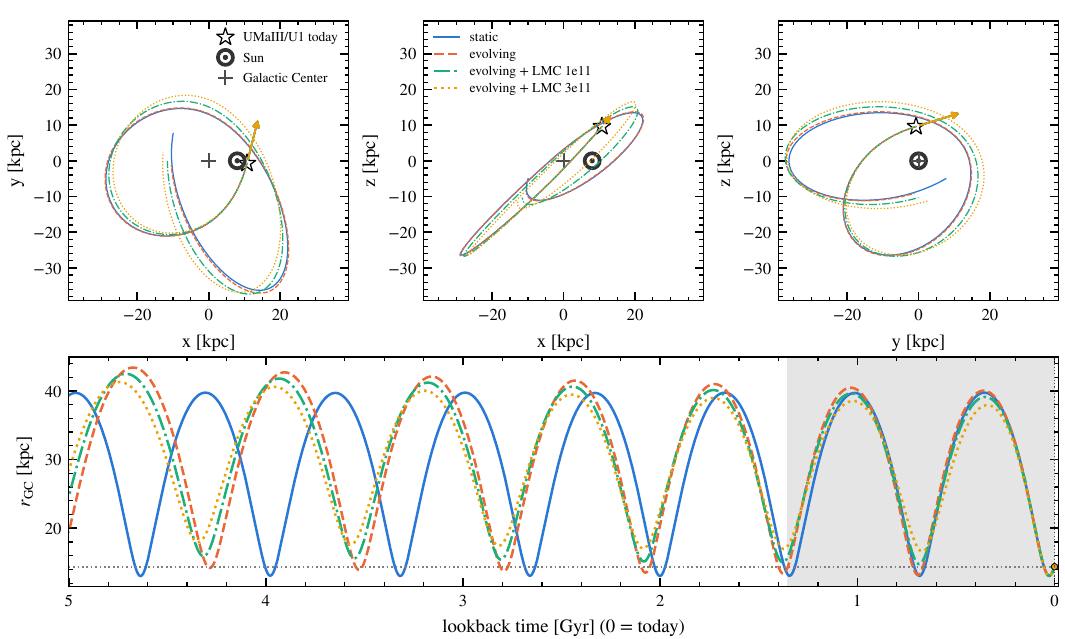}
    \caption{Comparison between the integrated orbits of a point-mass in each of the potentials that we test. To aid clarity, we only plot the final two projected orbits (top-row) and show 5 Gyr of evolution for the point-mass' distance from the MW's center (bottom-row). All orbits converge in the final $\sim200$~Myr by construction. The orbits start to diverge after this point, most notably with the static potential having consistently smaller pericenters and apocenters. The addition of the LMC results in a similar compression of the pericenter and apocenter that is magnified by the mass of the modeled LMC. We attribute this to the changed orbit since the LMC's effect is minimal until $\sim2$~Gyr before the present day.}
    \label{fig:orbit_comparison}
\end{figure*}

\begin{table*}
\centering
\caption{The cluster's initial position and velocity for each potential combination used. The initial conditions in the LMC potentials are MW centered.}
\begin{tabular}{||c c c c c c c c c c||} 
 \hline
 MW Potential & MW $M_{\rm vir}(z_{\rm form})$ ($\rm{M}_\odot$) & LMC Mass ($\rm{M}_\odot$) & Formation time (Gyr) & X (kpc) & Y (kpc) & Z (kpc) & $v_x$ (km/s) & $v_y$ (km/s) & $v_z$ (km/s) \\ [0.5ex] 
 \hline
 Static & $1.02\times10^{12}$ & N/A & 10 & 15.7 & -7.7 & -15.6 & -22.3 & 192.9 & 82.6\\
 Static & $1.02\times10^{12}$ & N/A & 12 & 1.6 & -26.4 & 2.0 & 100.5 & 120.8 & -112.8\\
 Evolving & $3.06\times10^{11}$ & N/A & 10 & 50.4 & -0.7 & 9.7 & -34.7& 57.1 & 44.5 \\
 Evolving & $8.66\times10^{10}$ &  N/A & 12 & 23.4 & 18.4 & 21.2 & -34.4 & 94.8 & 79.1\\
 Evolving & $3.06\times10^{11}$ & $1\times10^{11}$ & 10 & 43.9 & -5.5 & 13.5 & -58.1 & 75.7 & 40.9 \\
 Evolving & $8.66\times10^{10}$ & $1\times10^{11}$ & 12 & 27.7 & 26.2 & 33.9 & -39.1 & 71.1 & 45.4\\
 Evolving & $3.06\times10^{11}$ & $3\times10^{11}$ & 10 & 32.2 & -4.8 & 15.7 & -75.7 & 111.8 & 31.1\\
 Evolving & $8.66\times10^{10}$ & $3\times10^{11}$ & 12 & 38.9 & 17.9 & 35.0 & -42.7 & 75.4 & 23.0\\
 \hline
\end{tabular}
\label{tab:ics}
\end{table*}

\subsection{Milky Way potential and orbit integration}

We model the orbital evolution of the U1/UMaIII assuming it is a star cluster under three different assumptions about the potential of the Milky Way system: 1) a static (non-evolving) Milky Way potential described in \citet{bovyGalpyPythonLIBRARY2015}; 2) an evolving Milky Way potential, as described in \citet{gomezIdentificationMergerDebris2010} and implemented in \texttt{PeTar}'s \texttt{MWPotentialEvolve}; and 3) the evolving Milky Way potential combined with the LMC potential, as described below.

We construct the Milky Way's potential using the functional forms of \texttt{MWPotential2014} \citep{bovyGalpyPythonLIBRARY2015}. The potential is a sum of the potentials of the dark matter halo, disk, and bulge. The dark matter halo density profile is assumed to be of an NFW  form \citep{Navarro.etal.1997}, with a dark matter mass within the virial radius of $M_{\rm{vir}}=9.32\times10^{11}\, \rm{M}_\odot$ and a concentration of $c_{\rm{vir}}=11.26$. We define the virial radius as the radius enclosing a mean density $\Delta_{\rm{c}}\rho_{\rm{c}}$, where $\rho_{\rm{c}}$ is the critical density and $\Delta_c=102.65$ for our chosen cosmology ($H_0=67.66$~km\,s$^{-1}$\,Mpc$^{-1}$, $\Omega_\Lambda=0.6889$ and $\Omega_m=0.3111$, \citealt{aghanimPlanck2018Results2020}) we calculate $R_{\rm{vir}}=257.4$~kpc for our halo. 

The disk potential is described as a Miyamoto-Nagai profile \citep{miyamotoThreeDimensionalModelsDistribution1975} with a mass of $7.95\times10^{10}\,\rm{M}_\odot$, scale length of $a = 3.16$~kpc, and a scale height $b = 0.295$~kpc. 
The bulge density is modeled with a spherical power-law density profile with a cut off,
\begin{equation}
    \label{eq:mn_bulge}
     \rho \propto r^{-\alpha}\exp[-(r/r_c)^2],
\end{equation}
where $\alpha=1.8$ and $r_c=2.0$~kpc is the cut-off radius, and has a total mass of $5.24\times10^{9}\,\rm{M}_\odot$. The total mass within $R_{\rm vir}$ is thus $M_{\rm{vir}}\approx1.02\times10^{12}\,\rm{M}_\odot$, which agrees with recent observational estimates \citep[e.g.,][]{Cautun.etal.2020,Roche.etal.2024, Kravtsov.Winney.2024}, and in particular with the recent estimate by the DESI collaboration  \citep[][]{Aganze.etal.2026}.

Assuming static MW potential, while the actual potential is evolving, may significantly bias the inferred orbital parameters and in particular, the orbit pericenter during early stages of evolution \citep{Santistevan.etal.2024}. To study the effect of such an evolving potential, we carry out simulations with with the halo evolution model of \citet{gomezIdentificationMergerDebris2010}, which assumes that each potential component's mass evolves according to
\begin{equation}
    M(z)=M_0 \exp \left[-a_cSz\right]
\end{equation}
\citep[described by Equation 5 of ][]{wechslerConcentrationsDarkHalos2002}, with $S=2$ and $a_c=0.35$.
The evolution of the concentration, $c(z)$, starting its initial value, $c_0$, is described by
\begin{equation}
    c(z)=c_0/(1+z)
\end{equation}
The disk and bulge scale masses and lengths are assumed to grow according to the halo virial mass and radius respectively \citep{bullockTracingGalaxyFormation2005}.
The initial masses for the potentials at the time of cluster formation are shown in Table~\ref{tab:ics}. We assume the lookback formation times of 10 and 12 Gyr, consistent with the estimate of U1/UMaIII age and its uncertainties \citep{smithDiscoveryFaintestKnown2024}.

In the simulations with the LMC, we use the evolving potential for the Milky Way and add an LMC analog on the orbit described below. The LMC is modeled as a Hernquist sphere \citep{hernquistAnalyticalModelSpherical1990} of constant mass and no disk\footnote{Our implementation of the LMC follows the LAPIS26 \texttt{dynamical\_friction\_MWLMC\_tutorial.ipynb} script; please refer to this for further detail.}. Following \citet{garavito-camargoHuntingDarkMatter2019}, we set the scale radius so that the circular velocity: $v_c(8.7~\rm kpc)=91.7$~km\,s$^{-1}$ \citep{vandermarelTHIRDEPOCHMAGELLANICCLOUD2013}. 

We integrate the MW-LMC pair backward as a two-body system, so that we capture the reflex motion of the MW's center. The LMC also experiences Chandrasekhar dynamical friction \citep{chandrasekharDynamicalFrictionGeneral1943} from the MW with the velocity dispersion of \citet{zentnerHaloSubstructurePower2003} and the Coulomb logarithm described in \citet{vandermarelM31VELOCITYVECTOR2012}. The LMC's present-day position and velocity come from its observed sky position, line-of-sight velocity and proper motion \citep{Kallivayalil.etal.2013} and distance \citep{pietrzynskiDistanceLargeMagellanic2019}: $\mathbf{x}_{\rm LMC}=(0.85,\,-40.62,\,-27.54)$~kpc, $\mathbf{v}_{\rm LMC}=(56.3,\,-241.9,\,216.8)\,\rm km\,s^{-1}$. We consider two models in which the LMC mass is bracketed by its allowed values  of $1-3\times10^{11}\,\rm{M}_\odot$ \citep{,beslaOrbitalDynamicsLMC2026}.

We use Galactocentric Cartesian coordinates with the Sun at (+8.0, 0, 0) kpc, a circular velocity of $V_0=220\,\rm km\,s^{-1}$ and the solar motion of \citet{schonrichLocalKinematicsLocal2010}. To obtain the initial position and velocity of the cluster, we integrate from the present-day position, taking values from \citet{smithDiscoveryFaintestKnown2024}: $\rm{R.A.}=11^h38^m49^s.8$, $\rm{Decl}=+31^\circ4'42''$, $d=10$~kpc, $(\mu_{\alpha}\cos\delta,\mu_\delta)=(-0.75,1.15)$~mas yr$^{-1}$, $\langle v_\odot \rangle=88.6$~km s$^{-1}$, back 10 and 12 Gyr within each potential evolution choice. Without the LMC we use \texttt{galpy} \citep{bovyGalpyPythonLIBRARY2015} with the MW at rest at the origin. With the LMC, we integrate in the inertial frame of the MW--LMC pair using \texttt{gala} \citep{price-whelanGalaPythonPackage2017}, which matches the MW's frame today. Before the present day, the MW center moves along its reflex orbit.

We provide U1/UMaIII initial positions and velocities estimated for each potential evolution choice in Table~\ref{tab:ics}. The choice of potential evolution leads to differences in the initial orbital evolution of the cluster, as the mass of the Milky Way progenitor is smaller in the evolving potential during early stages.  In particular, in the evolving potential, the cluster initially has a significantly larger apocenter, pericenter, and orbital period (see lower panel in Fig.~\ref{fig:orbit_comparison} below). However, the orbits become quite similar in the last two Gyr of evolution as host potentials in both static and evolving cases become similar, as can be seen in Figure~\ref{fig:orbit_comparison}. 

The addition of the LMC has a more noticeable impact: given that the recent pericenter before present day of U1/UMaIII's in the potential with the LMC is significantly smaller due to the compressive effect of the LMC potential on satellite orbits, the previous evolution before the approach of the LMC occurs on an orbit with larger pericenter and apocenter compared to the case without the LMC, as can be seen in Figure~\ref{fig:orbit_comparison}. This leads to slower mass loss by a cluster.  We can thus consider the runs with the evolving + LMC potential as a limiting case where we expect to see the least amount of tidal stripping and the static potential without the LMC as the case with the largest amount of stripping.

\subsection{The star cluster model}

We model each star cluster using $N$ particles in a spherically symmetric \citet{kingStructureStarClusters1962} model with a central concentration of $W_0=5.0$, an isotropic velocity distribution, and no initial mass segregation. An initial half-mass radius $r_h=3$ pc is chosen following \citet{devlinReevaluatingUMa3U12025}, but we also explore how results vary with the different choice of the initial cluster size. The metallicity ($Z=0.0001$) is the same for all simulations. We utilize \texttt{McLuster} to initialize our clusters \citep{kupperMassSegregationFractal2011} with masses drawn from the initial mass function (IMF) of  \citet{baumgardtEvidenceBottomlightInitial2023}:
    \begin{equation}
        \xi(m)dm\sim
        \begin{cases}
            m^{-0.3}dm, & m<0.4M_{\odot} \\
            m^{-1.65}dm, & 0.4 \leq m < 1.0 M_{\odot} \\
            m^{-2.3}dm, & 1.0M_{\odot} \leq m < 100M_{\odot}.
        \end{cases}
    \end{equation}
This IMF is adjusted from the traditional Kroupa IMF to describe mass distribution in star clusters better, so that the average mass is $\langle m \rangle\approx 1M_{\odot}$ compared to $\langle m \rangle\approx 0.4 M_{\odot}$ for the Kroupa IMF \citep{baumgardtEvidenceBottomlightInitial2023}. Runs with initial binaries have 50\% of stars in binaries, this is motivated by recent observational studies that found that primary stars with $M\approx1M_\odot$ in young star clusters in the Galactic disk had a multiplicity fraction of $\sim50\%$ \citep{offnerOriginEvolutionMultiple2023}.

\subsection{Stellar evolution models}
\label{sec:stevo_models}

We model star cluster evolution using two distinct models of stellar evolution. The first is an older model of \citet{hurleyComprehensiveAnalyticFormulae2000, hurleyEvolutionBinaryStars2002} used by \citet{devlinReevaluatingUMa3U12025}, which we use for comparisons with that study. In this model, all stars of initial mass $\gtrsim 8\, M_\odot$ explode as supernovae, and the remnant black holes (BHs) and neutron stars (NSs) they leave behind receive natal kicks that are larger than the cluster's escape speed. Following \citet{devlinReevaluatingUMa3U12025}, we consider models in which none of the remnants are retained (0\% retention). These authors also considered models in which 10\% of the remnants are randomly selected not to receive a natal kick and are retained. We do not consider such models and instead use simulations with an updated stellar evolution model, in which the retention of remnants is modeled self-consistently.

The second model -- the fiducial model in the public \textsc{PeTar} version -- is based on the model of  \citet{banerjeeBSEStarTrackImplementations2020}, which includes several significant updates to the \citet{hurleyComprehensiveAnalyticFormulae2000,hurleyEvolutionBinaryStars2002} model. We adopt this model with default settings\footnote{\texttt{nsflag}=3, \texttt{bhflag}=2, \texttt{kmech}=1, \texttt{ecflag}=1} which includes updated mass prescriptions for remnant NSs and BHs, rapid supernova mechanisms from \citet{Fryer.etal.2012}, revised pair-instability and pulsational pair-instability supernova (PISN/PPISN) treatment, updated stellar wind mass-loss rates for massive stars, and 
updated black hole natal kick prescriptions (momentum-conserving kicks).  

A key feature of the 
\citet{banerjeeBSEStarTrackImplementations2020} model is the self-consistent treatment of natal kicks for
both the compact remnants formed through standard core-collapse supernova events {\it and} \emph{failed} (or \emph{direct-collapse}) supernovae. In standard core-collapse supernovae, the asymmetric ejection of baryonic
material and/or an anisotropic neutrino flux impart a natal kick on the
newborn neutron star or black hole \citep{Hobbs.etal.2005, Janka.2013}. However, it is currently thought that for many massive stars the supernova shock
may fail to revive entirely due to the large ram pressure of infalling stellar material, which leads to 
shock stalling and collapse of the entire envelope directly
onto the compact remnant, forming a black hole without any significant
baryonic ejecta and correspondingly negligible velocity kick \citep{OConnor.Ott.2011, Fryer.etal.2012}.
Observational support for this channel comes from the apparent absence of
core-collapse supernovae from progenitors more massive than
$\sim 18\,\mathrm{M_\odot}$ \citep{Smartt.etal.2009} and, most directly,
from the disappearance of the $\sim 25\,\mathrm{M_\odot}$ red supergiant
N6946-BH1, which brightened briefly in 2009 and subsequently vanished
without producing a detectable supernova remnant
\citep{Gerke.etal.2015,Adams.etal.2017}. About 10-30\% of all massive stars are thought to undergo such end to their evolution \citep{Adams.etal.2017}. Such models thus predict that a significant fraction of massive star remnants receive no kicks and remain bound to the cluster at the end of stellar evolution. 
 
The \citet{banerjeeBSEStarTrackImplementations2020} model implemented in the \textsc{PeTar} code models this via the fallback parameter: the natal kick magnitude $v_{\rm kick}$ is
modulated as
\begin{equation}
    v_{\rm kick} = v_{\rm kick,0}\,(1 - f_{\rm fb}),
\end{equation}
where $v_{\rm kick,0}$ is drawn from a Maxwellian distribution
\citep{Hobbs.etal.2005}, so that $f_{\rm fb} = 1$ automatically yields
$v_{\rm kick} = 0$ for any remnant formed by direct collapse.
This prescription is shared by the delayed supernova engine
model of \citet{Fryer.etal.2012} and applies to both the standard,
momentum-conserving kick and the convection-asymmetry-driven kick
variants. For the full description of alternative kick prescriptions within this model and treatment of remnants formed by electron-capture supernova we refer the reader to \citet{banerjeeBSEStarTrackImplementations2020}. 
 
As we show in Section \ref{sec:mass_evo}, the choice of stellar evolution model, in particular assumptions about a fraction of massive stars that end in failed supernovae and whose remnants remain bound in the cluster, affects its evolution via two- and three-body scattering of low-mass stars, drastically impacting long-term cluster evolution.

\begin{table*}
\centering
\caption{Summary of the simulations run. $s$ is the simulation number. $\rm{Potential}$ indicates which Milky Way potential was used during simulation (see Table~\ref{tab:ics} for details). $t_{\rm{form}}$ is the formation time of the cluster and the point at which a simulation starts. $M_i$ is the initial stellar mass in $M_\odot$. $N_i$ is the initial number of stars. $f_b$ is the initial binary fraction. $\rm{Stellar}$ $\rm{evolution}$ is which stellar evolution model was implemented, either the one described by \cite{banerjeeBSEStarTrackImplementations2020} or \cite{hurleyComprehensiveAnalyticFormulae2000}. $r_{h,0}$ is the cluster's initial half-mass radius. $t_\star-t_{\rm today}$ is when, relative to the present day, the cluster matches the number of UNIONS-observable stars described in Sec~\ref{sec:obs_epoch}. $R_{h}(t_\star)$ is the half-light radius of the remnant cluster at $t_\star$.}
\label{tab:sims}
\begin{tabular}{||c c c c c c c c c c||} 
\hline
Run & Potential & $t_{\rm form}$ & $M_i$ & $N_i$ & $f_b$ & Stellar evolution & $r_{\rm h,0}$ & $t_\star - t_{\rm today}$ & $R_{\rm h}(t_\star)$ \\
 & & [Gyr] & [M$_\odot$] & & & & [pc] & [Gyr] & [pc] \\
\hline
1 & Static & 10 & 26{,}500 & 27{,}128 & 0.0 & Banerjee+2020 & 3 & $+0.07$ & $11.3^{+2.4}_{-1.6}$ \\  
2 & Static & 10 & 22{,}516 & 22{,}793 & 0.5 & Banerjee+2020 & 3 & $+0.61$ & $4.2^{+1.9}_{-0.7}$ \\  
3 & Static & 12 & 33{,}500 & 34{,}366 & 0.0 & Banerjee+2020 & 3 & $+0.57$ & $10.2^{+7.3}_{-3.7}$ \\  
4 & Static & 12 & 24{,}002 & 24{,}546 & 0.5 & Banerjee+2020 & 3 & $+0.57$ & $7.2^{+2.3}_{-3.8}$ \\  
5 & Evolving & 10 & 25{,}000 & 25{,}540 & 0.0 & Banerjee+2020 & 3 & $+0.12$ & $15.4^{+1.0}_{-1.2}$ \\  
6 & Evolving & 10 & 17{,}002 & 17{,}369 & 0.5 & Banerjee+2020 & 3 & $+1.23$ & $5.7^{+3.6}_{-1.5}$ \\  
7 & Evolving & 12 & 31{,}001 & 31{,}877 & 0.0 & Banerjee+2020 & 3 & $+0.09$ & $16.0^{+0.4}_{-2.4}$ \\  
8 & Evolving & 12 & 21{,}001 & 21{,}333 & 0.5 & Banerjee+2020 & 3 & $+0.20$ & $10.9^{+0.7}_{-0.6}$ \\  
\hline\hline
9 & Evolving + LMC ($10^{11}$ M$_\odot$) & 12 & 26{,}500 & 27{,}128 & 0.0 & Banerjee+2020 & 3 & — & no $t_\star$ \\  
10 & Evolving + LMC ($10^{11}$ M$_\odot$) & 12 & 21{,}548 & 21{,}794 & 0.5 & Banerjee+2020 & 3 & $-0.81$ & $15.1^{+5.8}_{-5.2}$ \\  
11 & Evolving + LMC ($3\times10^{11}$ M$_\odot$) & 12 & 23{,}000 & 23{,}337 & 0.0 & Banerjee+2020 & 3 & $+0.15$ & $21.1^{+0.6}_{-0.3}$ \\  
12 & Evolving + LMC ($3\times10^{11}$ M$_\odot$) & 12 & 21{,}548 & 21{,}794 & 0.5 & Banerjee+2020 & 3 & $-0.74$ & $8.0^{+3.1}_{-2.6}$ \\  
\hline\hline
13 & Static & 10 & 10{,}003 & 10{,}475 & 0.0 & Banerjee+2020 & 3 & $-5.40$ & $10.2^{+6.3}_{-3.0}$ \\  
14 & Static & 10 & 10{,}003 & 10{,}475 & 0.0 & Banerjee+2020 & 2 & $-3.34$ & $5.1^{+3.3}_{-2.3}$ \\  
15 & Static & 10 & 10{,}003 & 10{,}475 & 0.0 & Banerjee+2020 & 1 & $+1.57$ & $8.0^{+1.1}_{-1.5}$ \\  
16 & Static & 10 & 10{,}003 & 10{,}475 & 0.0 & Banerjee+2020 & 0.5 & — & no $t_\star$ \\  
17 & Static & 10 & 10{,}003 & 10{,}475 & 0.5 & Banerjee+2020 & 3 & $-2.70$ & $5.1^{+1.0}_{-1.8}$ \\  
\hline\hline
18 & Static & 12 & 5{,}753 & 6{,}000 & 0.0 & Banerjee+2020 & 3 & $-8.27$ & $14.2^{+3.5}_{-7.1}$ \\  
19 & Static & 12 & 5{,}753 & 6{,}000 & 0.0 & Hurley+2000 & 3 & $-0.05$ & $3.4^{+0.7}_{-0.7}$ \\  
20 & Evolving + LMC ($3\times10^{11}$ M$_\odot$) & 10 & 2{,}606 & 2{,}709 & 0.0 & Hurley+2000 & 3 & $-0.15$ & $4.8^{+0.5}_{-0.5}$ \\  
\hline
\end{tabular}
\end{table*}

\subsection{Estimating bound mass}
\label{sec:bound}

At each snapshot we determine which stars are bound. To accomplish this, we compute the density center of the cluster following \citet{casertanoCoreRadiusDensity1985}. Specifically, we estimate the local mass density around each star as the summed mass of its six nearest neighbors divided by the volume of the sphere extending to its seventh nearest neighbor. Excluding the seventh neighbor's mass makes the estimator unbiased \citep{casertanoCoreRadiusDensity1985}. The density center is then the average of the positions weighted by these local densities.

Bound membership is determined iteratively for each snapshot. Starting at the first snapshot, all stars are initially considered bound. In each subsequent snapshot, we use the previous snapshot's bound particles to calculate the new density center and the bound mass $M_{c}$. The tidal radius is calculated using Equation \ref{eq:tid_rad} 
\begin{equation}
\label{eq:tid_rad}
r_{\rm{tidal}} = \left(\frac{G M_{c} R_{G}^2}{2V_{G}^2}\right)^{1/3}    
\end{equation}
\citep{baumgardtDynamicalEvolutionStar2003}, where $R_{G}$ is the distance of the cluster from the Galactic Center, and following \citet{devlinReevaluatingUMa3U12025}, we use $V_{G}$, the cluster's instantaneous orbital velocity, in place of the circular velocity in \citet{kingStructureStarClusters1962}'s original formula. All stars within the tidal radius of the density center, including previously unbound stars, are considered to be bound. Membership is thus only spatial, with no energy cut. The density center, $M_{c}$, and $r_{\rm{tidal}}$ are recomputed using this new set. This process is repeated until the change in the bound cluster mass $|\Delta M_{c}|/M_c<10^{-4}$. We consider the cluster to be dissolved once eight or fewer bound stars remain.

\subsection{Replicating observed UNIONS1/Ursa Major III system}
\label{sec:repl_obs}

At each snapshot we determine which stars are visible by first removing all compact stellar remnants and naked $\rm{He}$ stars. We assign all remaining stars absolute magnitudes from a PARSEC isochrone \citep{Bressan.etal.2012} with the formation age of the simulation (10 Gyr or 12 Gyr) and assume a metallicity of $Z=0.0001$ ($\rm [Fe/H]=-2.21$). Main sequence stars are assigned magnitudes by interpolating their initial mass along the isochrone. Evolved stars are matched to the isochrone using their luminosity and effective temperature.

We then add the distance modulus and an extinction of $A_V=0.057$\,mag obtained using \citet{schlaflyMEASURINGREDDENINGSLOAN2011}, queried at IRSA. We apply two magnitude cuts: the first is $i>17.5$ from the saturation limit of the $i$-band Pan-STARRS imaging used to discover U1/UMaIII \citep{smithDiscoveryFaintestKnown2024} and the second is $i<23.5$ from the completeness limit of Pan-STARRS. To estimate the number of stars that would be observed in the UNIONS survey, in addition to these magnitude cuts we only select the bound stars within an ellipse with a semi-major axis of four times the half-light radius ($4\times r_{h}=12$ pc) and with an ellipticity of $\epsilon=0.5$  \citep[see Table 2 in][]{smithDiscoveryFaintestKnown2024} centered on the density center determined as described in Section \ref{sec:bound}. When the cluster is not at the observed position of U1/UMaIII we place each star at a fixed distance of $10$~kpc (matching the observed distance \citep{smithDiscoveryFaintestKnown2024}) and sample if the star is within the ellipse from 100 random lines of sight and if the star is within 50\% of the ellipses it is classified as bound. We refer to these visibility cuts as UNIONS-visible or UNIONS-observable, following \citet{devlinReevaluatingUMa3U12025}'s convention.

\subsection{Selecting observing epoch}
\label{sec:obs_epoch}

There is certain ambiguity in the choice of simulation snapshot that matches the current state of the observed system because its age estimate has uncertainty \citep{smithDiscoveryFaintestKnown2024} and the simulated orbit may not match the orbit of the real system exactly. Within our simulations, choosing the simulation epoch in which the number of UNIONS-observable stars (as determined by the method described in Sec~\ref{sec:repl_obs}) matches that in the observed U1/UMa III \citep{smithDiscoveryFaintestKnown2024}, as was done in \citet{devlinReevaluatingUMa3U12025}, generally results in a location on the sky and distance to the center of the Milky Way that is different from U1/UMaIII. This is acceptable if we are primarily interested in the overall properties of the stellar stream of stars stripped from the cluster, but is not optimal if we want to evaluate the density of stream stars seen by an observer on Earth. We also note that, since the visibility of a star is determined with an isochrone fixed to the age of the cluster at the present day, the determination of this epoch is only accurate around the present day. When we report results at this snapshot, we indicate them with $t_\star$.  

For the majority of our results we instead consider the snapshot in the simulation where the remnant most closely matches U1/UMaIII observed on-sky location. By construction this is at $t=0$. This means that the remnant are at the correct distance $d=10\pm1$~kpc \citep{smithDiscoveryFaintestKnown2024}. However, since it is extremely difficult to tune a simulation to have the exact observed number of visible stars $N_\star=21_{-5}^{+6}$ and be at the correct distance, our remnants have slightly more observable, bound stars (this ranges from 32 to 110 stars for simulations 1-8). We find that this does not have a significant impact on the observed stellar streams.  

\section{Results}
\label{sec:results}

\subsection{Bound mass evolution and effects of stellar evolution model choice}
\label{sec:mass_evo}

\begin{figure}
    \centering
    \includegraphics[width=\columnwidth]{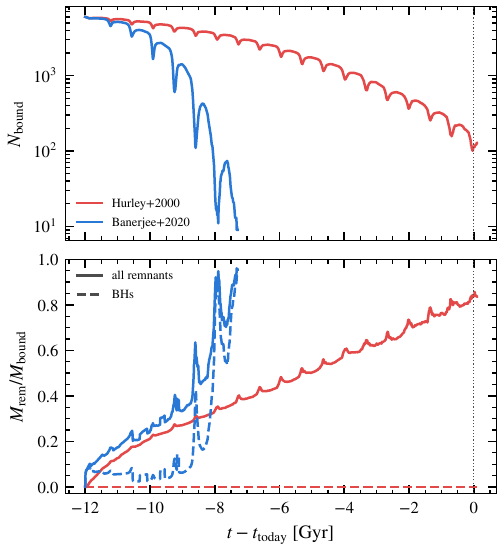}
    \caption{The top panel shows number of bound stars from simulations 18 (blue) and 19 (red). The bottom panel depicts the mass fraction of the cluster's bound mass in stellar remnants, with the black hole contribution shown separately with the dashed lines.  Both simulations 18 and 19 evolve the cluster of $N=6000$ stars with no binaries for 12 Gyr in a static Milky Way potential, but simulation 19 uses \citet{hurleyComprehensiveAnalyticFormulae2000, hurleyEvolutionBinaryStars2002} stellar evolution model and simulation 18 uses \citet{banerjeeBSEStarTrackImplementations2020} model. The figure shows that the choice of stellar evolution model has a dramatic effect on the cluster evolution due to different fractions of massive remnants resulting in these models (see lower panel and discussion in the text).}
    \label{fig:devlin_bse_comp}
\end{figure}

Figure~\ref{fig:devlin_bse_comp} shows the evolution of the number of bound stars in simulation 19 run with the stellar evolution model of \citet{hurleyComprehensiveAnalyticFormulae2000,hurleyEvolutionBinaryStars2002} used in simulations of \citet{devlinReevaluatingUMa3U12025} and in simulation 18 run with the stellar evolution model of \citet{banerjeeBSEStarTrackImplementations2020}. Both simulations started with identical initial conditions and orbital parameters. The figure also shows the evolution of the mass fraction in massive (black hole) remnants in these runs in the bottom panel.

We can see that the evolution in simulation 18 is much faster than in simulation 19: the former ends up with fewer than 10 bound stars just 5 Gyr after the cluster birth, while the latter still contains $\approx 100$ bound stars at the present epoch. The evolution of simulation 19 here agrees qualitatively with results of \citet{devlinReevaluatingUMa3U12025}, which were based on simulations with the same stellar evolution model of \citet{hurleyComprehensiveAnalyticFormulae2000,hurleyEvolutionBinaryStars2002}. In particular, although we only show the evolution until the present time in the figure, we found the remaining lifetime until dissolution after reaching the observed number of stars visible in the UNIONS survey to be $2.4$~Gyr, which is in good agreement with $2.7\pm0.4$~Gyr estimated by \citet{devlinReevaluatingUMa3U12025}.

On the other hand, rapid mass loss in simulation 18 is in agreement with results of simulations of \citet[][see their Fig. 2]{Rostami_Shirazi.etal.2025}, in which almost all of the black hole remnants are assumed to be retained and where the authors concluded that a much larger initial mass of the cluster \mbox{($\sim 5\times 10^4-10^5\, M_\odot$)} was required to survive until today. 

This stark difference in the evolution rates is due to different assumptions about the fate of massive supernovae remnants in the two stellar evolution models. In the \citet{hurleyComprehensiveAnalyticFormulae2000,hurleyEvolutionBinaryStars2002}  model, all of the supernovae explode and their black hole and neutron star remnants receive velocity kicks. Given the shallow potential well of the cluster, all remnants quickly leave the system after receiving the kick. In the model of \citet{banerjeeBSEStarTrackImplementations2020}, however, a significant fraction of supernovae fail to explode and collapse into black holes and these remnants receive little or no natal kick \citep[][see Sec. ~\ref{sec:stevo_models} above]{Fryer.etal.2012}. Thus, a significant population of massive remnants is retained and they strongly affect subsequent evolution by scattering low-mass stars and ejecting them and one another from the cluster. 

The lower panel of Figure~\ref{fig:devlin_bse_comp} shows the evolution of the bound mass fraction in remnants and the contribution of massive black hole remnants. We can see that the fraction in massive black hole remnants is non-zero in simulation 18 and increases sharply right before cluster disruption after $\approx 5$ Gyr. During the last $\sim 2$ Gyr of evolution before disruption, when mass loss accelerates dramatically, black holes constitute $\approx 89-95\%$ of the bound mass, although this fraction fluctuates significantly as individual black holes are stripped or ejected from the cluster.  

Interestingly, \citet{devlinReevaluatingUMa3U12025} also found that the cluster is dominated by dark remnants in the final stages of disruption in the simulations in which they retain 10\% of the supernovae remnants by hand. However, the effect of the remnants on bound mass evolution in their simulations is much smaller than we find here. In particular, a cluster of initial mass of $7200\, M_\odot$ survives for >12 Gyr in their simulations with a $10\%$ retained mass fraction, and there is no drastic difference in time to dissolution after the present epoch (see their Figures 1 and 2). This difference most likely arises from the average mass of the remnant, which is considerably lower in their simulations compared to the typical remnant masses in the model of \citet{banerjeeBSEStarTrackImplementations2020}.

\begin{figure}
    \centering
    \includegraphics[width=\columnwidth]{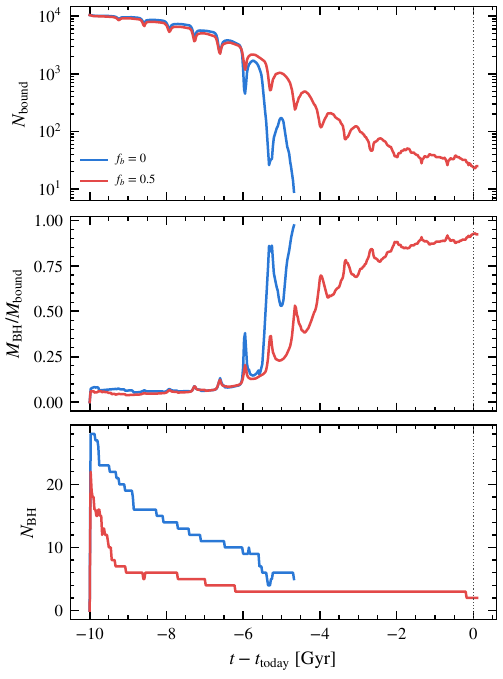}
    \caption{The effect of the initial binary fraction on the evolution of the number of bound stars (top panel), the bound black hole mass fraction (middle panel), and the number of bound black holes (bottom panel) for simulation 13 (blue) and 17 (red). Both simulations use the same set of initial parameters ($M=10{,}000$M$_\odot$, a static Milky Way potential, and cluster formation time of 10 Gyr ago) but assume different initial binary fractions: $f_b=0$ in simulation 13 and $f_b=0.5$ in simulation 17. The figure shows that zero initial binary fraction results in a much faster disruption of the cluster compared to the $f_b=0.5$ case. The evolution of the number of bound black holes in the lower panel shows that fewer massive black holes form in the model with close binaries, which results in smaller effect of these massive remnants on cluster evolution (see text for discussion). }
    \label{fig:fb_comp}
\end{figure}

\subsection{Effect of initial binary fraction on the cluster evolution}
\label{sec:fb_effect}

Figure~\ref{fig:fb_comp} shows the effect of assumptions about the initial binary fraction of stars by comparing the evolution of the number of bound stars in simulations with binary fractions of $f_b=0$ and $f_b=0.5$, with the latter choice in line with the observational estimates of binary fractions in globular clusters \citep{offnerOriginEvolutionMultiple2023}. The figure shows that a higher initial binary fraction results in a slower evolution of the bound mass. Although they evolve from the same initial location in the same static MW potential and have the same initial number of stars, the cluster with $f_b=0$ disrupts $\approx 4.5$ Gyr before the present, while the cluster with $f_b=0.5$ survives until the present time, where it has a similar number of bound stars as the observed U1/UMaIII system. Interestingly, the evolution during the first 4 Gyr is quite similar in both simulations, but deviates sharply after this. 

The lower panel of Figure~\ref{fig:fb_comp} provides a hint of the reason behind such divergent evolutionary paths. It shows the number of massive black holes, $N_{\rm BH}$ in the two simulations as a function of time and shows that the number of black holes in the simulation with $f_b=0.5$ is smaller both during the earliest and late stages of cluster evolution. In the binary model used in the McLuster initial model of \citet{kupperMassSegregationFractal2011}, binaries dominate for stars with mass $>5\,M_\odot$ and many of these are close binaries in which evolution of massive stars proceeds differently. 

For example, the Roche-lobe overflow and common-envelope evolution remove the hydrogen envelope, often before or during core helium burning. The stripped star becomes a naked helium star, which loses mass further through strong helium-star winds. Consequently, its CO core grows less than it would in a single star of the same initial mass. The \citet{Fryer.etal.2012} prescription used by \citet{banerjeeBSEStarTrackImplementations2020} sets the remnant mass using the CO core mass as the final mass, which results in a lighter BH, or a neutron star, compared to a massive BH resulting from a single star. 

Another factor is that the fallback fraction and the probability of a failed supernova grow steeply with progenitor mass, and a smaller supernova progenitor mass resulting from evolution in close binaries results in a smaller fraction of failed supernovae and a larger number of remnants receiving a velocity kick which removes them from the cluster. Likewise, when a massive star in a binary loses mass during a supernova event, the remnant gets a Blaauw-type systemic kick. If the binary becomes unbound, the remnant inherits a velocity of the order of its pre-explosion orbital speed. In close massive binaries, that speed can be well above the escape velocity of the cluster and will thus result in removal of the remnant. 
Other potential effects may contribute to the difference, but their full exploration is beyond the scope of this study. 

The upper and middle panels of Figure~\ref{fig:fb_comp} show the evolution of the number of bound stars and the mass fraction in massive black holes. In the simulation with no binaries, 
the mass fraction in massive black holes spikes significantly at $t-t_{\rm today}\approx -6$ Gyr during one of the pericenter passages and the number of bound stars decreases dramatically, while the mass fraction in massive black holes spikes to $0.75-1$ shortly after this. The latter indicates a significant loss of predominantly low-mass stars during this epoch. 
In the simulation with $f_b=0.5$, on the other hand, the smaller number of massive remnants results in the more gradual loss of stars and a more gradual increase in the black hole mass fraction. Note that in both cases the final stages of cluster evolution when the number of bound stars falls to a couple dozen, the mass is dominated by the massive remnants which would result in a significant dynamical mass-to-light ratio of $\gtrsim 5-10$ \citep[cf. also][]{devlinReevaluatingUMa3U12025,Rostami_Shirazi.etal.2025}. 

This illustrates that in addition to the choice of stellar evolution model, the assumed binary fraction affects cluster evolution significantly. A smaller initial binary fraction results in a faster cluster mass loss, which increases the initial cluster mass required for its survival until the present. 
The caveat is that we have only explored sensitivity to the fiducial binary model adopted in the McLuster code \citep[see][for details]{kupperMassSegregationFractal2011} used to set up the initial conditions, and the magnitude of the effect may differ for other binary models.

\subsection{Effect of initial cluster size on the cluster evolution}
\label{sec:rh0_res}

\begin{figure}
    \centering
    \includegraphics[width=\linewidth]{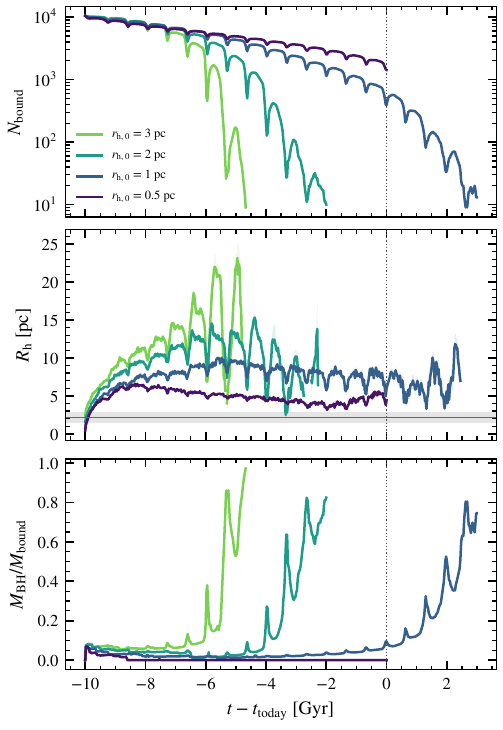}
    \caption{The effect of the initial half-mass radius ($r_{\rm h,0}$) choice on the cluster evolution. The top panel shows the number of bound stars, the middle panel shows the evolution of the half-light radius ($R_h$), and the lower panel shows the black hole mass fraction in the bound cluster mass in simulations 13--16. The simulations use the same initial cluster mass $M=10^4$M$_\odot$, no binaries, and evolve the cluster in the static MW potential starting 10 Gyr before the present epoch. The horizontal shaded band in the middle panel shows the present estimated circularized half-light radius of U1/UMaIII \citep{smithDiscoveryFaintestKnown2024}. The figure shows that simulations with smaller initial cluster size exhibit slower mass loss due to loss of massive remnants to scattering in their denser environment (see discussion in the text).}
    \label{fig:rh_comp}
\end{figure}

Given that we do not know the initial mass or size of the cluster, we should examine the effect of different assumptions about the initial size of the cluster on its evolution and the required initial mass for survival until the present. To this end, Figure~\ref{fig:rh_comp} shows the evolution of the number of bound stars, half-mass radius, and mass fraction in black holes for the simulations of a cluster with initial $N=10^4$ stars and initial half-mass radius from $r_{\rm h,0}=3$ pc to $r_{\rm h,0}=0.5$ pc (simulations 13-16 in Table~\ref{tab:sims}) evolved from the 10 Gyr before present in a static MW potential. All of the simulations used the stellar evolution model of \citet{banerjeeBSEStarTrackImplementations2020}. 

The evolution of the number of bound stars in the $r_{\rm h,0}=3$ pc is qualitatively similar to the cases we considered above: the cluster loses mass quickly and disrupts 4.5 Gyr before the present. The figure shows, however, that as initial size of the cluster is decreased, the mass loss becomes progressively slower, and clusters in simulations with $r_{\rm h,0}=1$ pc and $r_{\rm h,0}=0.5$ pc survive until the present time with the number of stars greatly exceeding the observed number of stars in U1/UMaIII. In these simulations the half-mass radius also stays smaller during the evolution and exhibits smaller fluctuations (see the middle panel of Figure~\ref{fig:rh_comp}). 

The origin of these differences is made clear by the lower panel of Figure~\ref{fig:rh_comp}, which shows the mass fraction in black hole remnants. Although all clusters start from the same initial conditions and develop the same number of such remnants, in runs with smaller initial size the subsequent number of remnants decreases. Black holes sink to the center and eject one another at a rate set by the cluster's relaxation time \citep{Kulkarni.etal.1993,Sigurdsson.Hernquist.1993,Breen.Heggie.2013}, so initially compact clusters lose their black holes early \citep{Pavlik.etal.2018,Kremer.etal.2019,Kremer.etal.2020,gielesMasslossRatesStar2023}. In fact, in simulation 16 with $r_{\rm h,0}=0.5$ pc, all of the black hole remnants leave the cluster after the initial $\approx 1.5$ Gyr of evolution. With no massive remnants left, the rate of scattering of low-mass stars is dramatically lower, and the evolution of the cluster becomes similar to the runs with the \citet{hurleyComprehensiveAnalyticFormulae2000} stellar evolution models. 

Note also that the final size in the $r_{\rm h,0}=1$ pc simulation is considerably larger than the current observed size of U1/UMaIII. As we discuss below, this is in line with most other simulations we considered, which tend to overestimate the final size of the cluster.  

Finally, we note that the slow-down of disruption in runs with initial sizes $\lesssim 1\,\rm pc$ compared to the $3$ pc is specific to the simulations using \citet{banerjeeBSEStarTrackImplementations2020} stellar evolution model due to the ejection of massive remnants in denser clusters. The effect is the opposite in the regime of small masses with \citet{hurleyComprehensiveAnalyticFormulae2000} stellar evolution model, in which massive remnants are ejected from the system upon their birth. In this case, a denser environment of smaller-size clusters results in faster relaxation and cluster disruption. Although not shown in Table~\ref{tab:sims}, we ran simulations similar to simulation 20 but with $r_{\rm h,0}=0.5$ pc and confirmed that the cluster in this case disrupts considerably faster than in the $r_{\rm h,0}=3$ pc case.

\begin{figure}
    \centering
    \includegraphics[width=\linewidth]{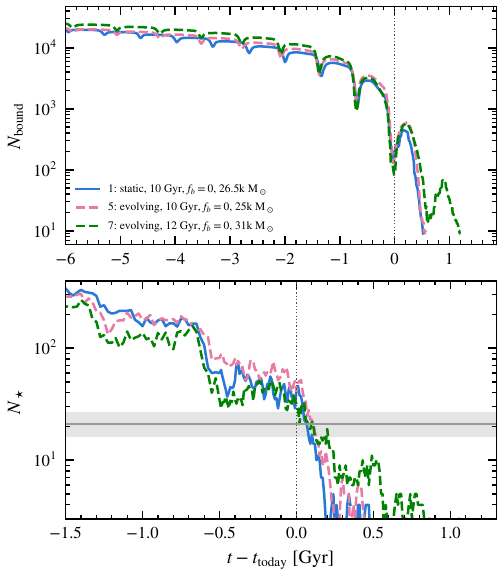}
    \caption{The evolution of the number of bound stars (top panel) and the number of bound stars observable in the UNIONS survey (bottom panel) in simulations 1, 5, and 7. All simulations adopt the same stellar evolution model of \citet{banerjeeBSEStarTrackImplementations2020} stellar evolution model and zero binary fraction, but evolve the cluster under different assumption about MW potential evolution (static vs. evolving) and for 12 or 10 Gyr. All three simulations result in the present-day number of observable stars close to the number of member stars in the U1/UMaIII system, shown by the grey band in the bottom panel \citep{smithDiscoveryFaintestKnown2024}. The figure illustrates how the uncertainties in the cluster age and our knowledge of MW potential evolution translate into the uncertainty in the initial cluster mass required to reach the current observed state of the system (see text for details). }
    \label{fig:suite_evolution}
\end{figure}

\subsection{Effect of cluster age and halo potential choice on the cluster evolution}
\label{sec:halo_pot_choice}

Figure~\ref{fig:suite_evolution} shows the evolution of the bound number of stars and the number of stars observable by the UNIONS survey in simulations 1, 5, and 7, which all have zero initial binary fraction and use the same stellar evolution model of \citet{banerjeeBSEStarTrackImplementations2020}, but differ in the initial mass and in the choice of MW potential evolution. 

The figure shows that in all three of the shown simulations, the late evolution of bound and observable stars is quite similar. In particular, all three simulations have the number of observable stars close to the number of member stars in the observed U1/UMaIII system, which is shown with the horizontal shaded gray band in the lower panel of the figure. However, the clusters in these simulations started with different initial masses and evolved for different amounts of time. 

Thus, the cluster in simulation 1 had an initial mass of $2.65\times 10^4\, M_\odot$ and evolved for 10 Gyr in a static MW potential. 
The cluster in simulation 7, on the other hand, orbited in the evolving potential and experienced a weaker tidal field in the past.
However, it evolved for 12 Gyr and thus had to start with an initial mass of $3.1\times 10^4\, M_\odot$ to result in a similar number of stars at the present epoch. This illustrates how the uncertainty in the age of the cluster translates into uncertainty of its initial mass. 

Likewise, comparison of simulations 1 and 5 illustrates how cluster evolution and its required initial mass depend on the assumption about evolution of the MW potential. The cluster in simulation 5 was evolved for 10 Gyr in the evolving MW potential and reaches a similar final number of stars with a somewhat smaller initial mass of $2.5\times 10^4\, M_\odot$ compared to the cluster in simulation 1, which had to start with the initial mass $2.65\times 10^4\, M_\odot$ to reach the same final configuration after 10 Gyr of evolution in the static MW potential. The effect of the assumption about potential evolution is thus non-negligible, but it is also considerably smaller than the effects of other model choices on the initial cluster mass, such as the choice of the stellar mass evolution, initial cluster size, or binary fraction. 

Here we only examined the effect of the choice of the MW halo evolution. In the real Milky Way, it is well known that the recent approach and pericenter passage of the LMC has a significant effect on the overall potential.
We consider the effect of the LMC on the cluster evolution next.

\begin{figure}
    \centering
    \includegraphics[width=\linewidth]{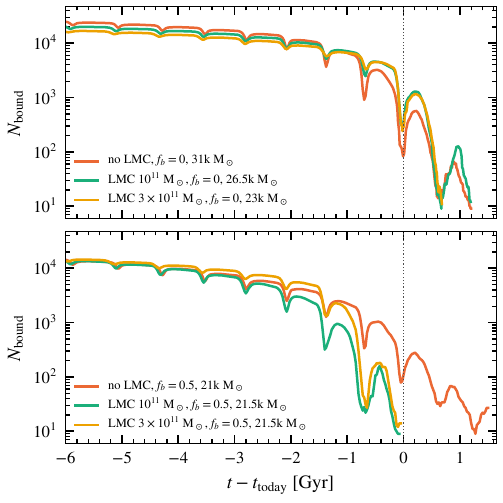}
    \caption{The evolution of the number of bound stars for clusters in an evolving MW potential with and without the LMC. The top panel compares simulations that have no initial binary populations (simulations 7, 9, 11) and the bottom panel compares simulations with an initial binary fraction $f_b=0.5$ (simulations 8, 10, 12). When there are no initial binaries, clusters within the  combined evolving MW and LMC potential (simulations 9 and 11) require a smaller initial cluster mass to reach the present day. When there are initial binaries simulations with the evolving MW potential and LMC (simulations 10 and 12) require a similar, or slightly larger initial cluster mass to survive until the present day.}
    \label{fig:lmc_suite_evolution}
\end{figure}
\subsection{The effect of LMC}
\label{sec:LMC_effect}

As we discussed in \S~\ref{sec:methods}, accounting for the LMC potential has a sizeable effect on the orbit of the cluster (see Figure~\ref{fig:orbit_comparison}. This is because the LMC is sufficiently massive to cause the reflex motion of the Milky Way \citep[e.g.,][]{Petersen.Penarrubia.2021,Erkal.etal.2021} and compression of the MW satellite distribution \citep{Kravtsov.Winney.2024}. 
Consequently, it decreases the pericenter of the cluster orbit in the last couple of periods to its current value. This means 
that the pericenter during earlier stages of evolution was considerably larger than in the orbits integrated in the MW potential without the LMC. Larger pericenter results in smaller tidal mass loss and smaller required initial cluster mass for survival until the present time. 

This is illustrated in the upper panel of Figure~\ref{fig:lmc_suite_evolution}, which shows the evolution of the number of bound stars in simulations without the LMC and with the LMC of two bracketing virial mass of $10^{11}\,M_\odot$ and $3\times 10^{11}\, M_\odot$. All simulations in the upper panel have no binaries and assume an evolving MW potential (simulations 7, 9, and 11 in Table~\ref{tab:sims}). As shown in the panel, runs with the LMC experience less tidal mass loss and end up with more bound stars at the present epoch, even though their initial cluster mass was only 75-- 85\% of the initial mass in the run without the LMC. The magnitude of the effect of the LMC on the initial cluster mass is thus comparable to the effect of uncertainties in cluster age and MW potential evolution discussed in \S~\ref{sec:halo_pot_choice} above. 

Interestingly, in the case of the LMC, the effect of initial binary fraction is non-trivial. The lower panel of Figure~\ref{fig:lmc_suite_evolution} shows that in the runs with higher initial binary fractions, the tidal mass loss rate during the last stages of evolution, when LMC effect on the orbit becomes significant, is higher compared to the run without the LMC started with approximately the same initial cluster mass. The origin of this effect is not clear. 

\begin{figure*}
    \centering
    \includegraphics[width=\textwidth]{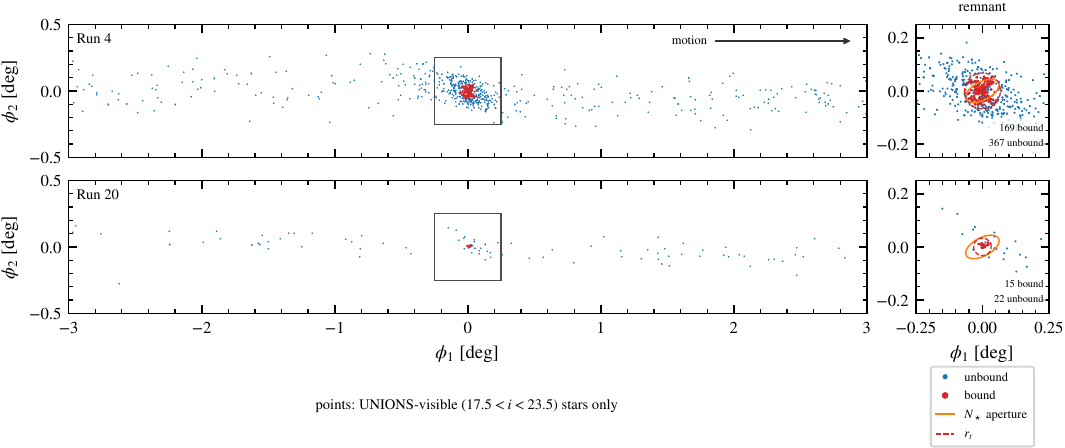}
    \caption{The stellar streams for simulations 4 and 20 on the sky in the frame centered on the remnant. Simulation 4 was evolved for 12 Gyr in a static MW potential with the stellar evolution model of \citet{banerjeeBSEStarTrackImplementations2020} and in which the required initial mass (and thus the stream mass) is $\approx 24,000\,M_\odot$. This simulation is representative of the simulations run with such a model and could be viewed as a typical "optimistic" expectation for the stellar stream mass. Simulation 20 was evolved for 10 Gyr in evolving MW potential and $3\times 10^{11}\,M_\odot$ LMC with the \citet{hurleyComprehensiveAnalyticFormulae2000,hurleyEvolutionBinaryStars2002} evolution model. This combination of parameters results in the lowest required initial mass of $\approx 2600\, M_\odot$ among the considered simulations and thus represents the most conservative expectation for the stream mass (see text for details).   
    For each stream, bound (red) and unbound (blue) stars are shown in the $\pm 3^\circ$ and $\pm 0.25^\circ$ regions. In simulation 20 the number of bound and unbound stars in the immediate vicinity of the cluster is comparable, while in simulation 4 the unbound stream stars dominate. We indicate the aperture used to determine the number of visible stars with an orange ellipse and the remnant's tidal radius with a dashed red line.}
    \label{fig:stream_map}
\end{figure*}

\subsection{The prominence of the stellar stream in the vicinity of the cluster remnant}
\label{sec:stellar_stream_res}

As we saw in the previous sections, the choices for different aspects of the cluster evolution model result in very different initial 
cluster mass required for survival until the present in the state comparable to the observed configuration of U1/UMaIII. Indeed, among the models in which the cluster survives until the present the initial
mass varies from $\approx 2600\,$ to $3.35\times 10^4\,M_\odot$ (see Table~\ref{tab:sims}), and is particularly sensitive to the choice of the stellar evolution model, initial cluster size, and assumed initial binary fraction. The implied range of the initial masses directly corresponds to the range of expected {\it total} mass of the stellar stream produced during cluster evolution, as nearly all of the initial mass is in the stream for a remnant consisting of just a few dozen of stars. 

However, the distribution of the stream stars and their density in the vicinity of the cluster remnant cannot be directly predicted from the initial mass because the mass loss rate in different models differs significantly during different stages of cluster evolution. Here we therefore present the distribution of stars in the streams in simulations representative of large and small initial cluster masses in Figure~\ref{fig:stream_map}. For the latter, we use simulation 20, in which we use model choices that all minimize the required initial cluster mass. In particular, we integrate the system for only 10 Gyr with a stellar evolution model without massive remnants in the evolving MW potential with a massive LMC of $3\times 10^{11}\, M_\odot$. We verified that the initial required mass for survival until the present in this run is the smallest, and other parameter choices (e.g., smaller size) lead to premature disruption. The case of run 20 should thus be considered the most conservative expectation for the total mass of the stream of the U1/UMaIII stream if it is a star cluster. We note, however, that this model is likely unrealistic because all model parameters and choices need to be tuned to their most conservative values and the expected stream is likely to have properties intermediate between the two shown cases. 

Figure~\ref{fig:stream_map} shows the distribution of stars observable in the UNIONS survey at the time when the remnant cluster matches U1/UMaIII's observed position. The distribution in each case is centered on the cluster remnant. In the case of simulation 20 shown in the bottom panel, there are 89 stars observable by UNIONS within $\pm 3^\circ$ of the remnant along the cluster orbit, with the number of such observable unbound stream stars in the immediate vicinity of $\pm 0.25^\circ$ comparable to the number of bound stars in the remnant (see the zoom-in panel on the right).  

In the more optimistic case of simulation 4, which was run with the \citet{banerjeeBSEStarTrackImplementations2020} stellar evolution model and with about nine times larger initial mass, there are 647 observable stream stars within $\pm 3^\circ$ of the remnant and 365 stream stars within inner $\pm 0.25^\circ$ around the remnant, which thus dominate bound member stars in the immediate vicinity of the system.  

Given that the cluster orbit is known, the sizeable number of stream stars expected even in the conservative case implies that the stream should be detectable in the vicinity of the cluster, even if it cannot be traced in its entirety. 

\section{Discussion}
\label{sec:discussion}

\subsection{Comparison with previous studies}
\label{sec:disc_comparison}

Our results agree with previous studies on the main qualitative conclusion: if
U1/UMaIII is a star cluster, it must have lost the overwhelming majority of its
initial mass due to internal interactions and tidal forces
\citep{Errani.etal.2024,devlinReevaluatingUMa3U12025,Rostami_Shirazi.etal.2025}. In all of our simulations that
reach a configuration comparable to the observed system, the initial cluster mass
exceeds the present-day stellar mass of U1/UMaIII
\citep[$M=16^{+6}_{-5}\,M_\odot$;][]{smithDiscoveryFaintestKnown2024} by a factor of
$\sim 100-2000$. Nearly all of the initial mass of the putative cluster therefore
now resides in its tidal stream. Although this conclusion is implicit in the results of the previous studies, they did not discuss implications for the existence of such a massive stellar stream and its potential detectability. 

The main difference between our study and previous work is that we model the
retention of compact remnants self-consistently, using the stellar evolution model
of \citet{banerjeeBSEStarTrackImplementations2020}, rather than prescribing it by hand. In this model, the
retained remnants are predominantly black holes formed through failed supernovae
and direct collapse, which receive little or no natal kick \citep{Fryer.etal.2012}. These black holes are
massive, with masses of up to several tens of $M_\odot$. This contrasts with the model used in \citet{devlinReevaluatingUMa3U12025} within the context of the \citet{hurleyComprehensiveAnalyticFormulae2000,hurleyEvolutionBinaryStars2002} stellar evolution model, in which massive remnants all receive natal kicks and thus leave the system. The simulations of \citet{devlinReevaluatingUMa3U12025} thus have no massive remnants or an arbitrary 10\% of remnants retained by hand. Even in the latter case, however, the model does not have failed supernovae producing massive remnants, and the remnant 
population therefore includes only neutron stars and low-mass black holes, and the mean remnant
mass is correspondingly lower.

We show that the magnitude of the effect of the choice of stellar evolution model depends on the initial 
size of the cluster. For the initial half-mass radius of $r_{\rm h,0}=3$ pc used by \citet{devlinReevaluatingUMa3U12025}, 
the difference in the required initial cluster mass is dramatic, $6000\, M_\odot$ vs $2.5-3.3\times 10^4\,M_\odot$ depending on other model choices. This is because in the \citet{devlinReevaluatingUMa3U12025} simulations with
10\% of retained remnants, the remnants have only a modest effect on the cluster evolution. In
our simulations with the \citet{banerjeeBSEStarTrackImplementations2020} model, the retained black holes
dominate the bound mass ($\approx 89$--$95\%$ during the final $\sim2$~Gyr
before dissolution) and drive rapid dissolution by scattering and ejecting
low-mass stars. This behavior is consistent with the well-known effect of black
hole subsystems in accelerating the evaporation of tidally limited clusters
\citep[e.g.,][]{Breen.Heggie.2013,Gieles.etal.2021}. 

However, when a smaller initial size is adopted ($r_{\rm h,0}=0.5-1$ pc), the higher stellar density results in a higher 
scattering rate and massive remnants leave the cluster during the first 1.5 Gyr of its evolution. The subsequent tidal mass loss is thus much smaller and is similar to that in the simulations of \citet{devlinReevaluatingUMa3U12025} with the \citet{hurleyComprehensiveAnalyticFormulae2000} model. 
The fraction and masses of retained massive black holes, which is sensitive to the adopted stellar evolution model and initial cluster size, therefore represent the single largest uncertainty in modeling U1/UMaIII as a cluster.

Our study also extends previous work by systematically exploring several other
model ingredients: the initial binary fraction, the
cluster age, the evolution of the Milky Way potential, and the presence and mass of
the LMC. The effect of changes in these model factors on the initial cluster mass (and thus the expected mass of its stellar stream) is smaller than the effect of the stellar evolution model and size discussed above. The cluster age, the evolution of the Milky Way
potential, and the LMC each change the required initial mass by $\approx 5-25\%$.
Increasing the age from 10 to 12~Gyr raises the required mass by $\approx 25\%$
(simulations 1 vs. 3 and 5 vs. 7). Evolving the Milky Way potential changes the required initial mass by
$\lesssim 10\%$ (simulations 1 vs.\ 5 and 3 vs.\ 7), while including the LMC reduces it by
$\approx15-25\%$ for clusters without binaries (simulations 7, 9, and 11).

Importantly, these effects are not simply additive. As noted above, the black hole
content of the cluster is set not only by the stellar evolution model but also by
the initial cluster size (and thus its density).  Likewise, the effect of the LMC reverses sign for clusters with
an initial binary fraction of $f_b=0.5$ (Fig.~\ref{fig:lmc_suite_evolution}), for reasons that
remain unclear. 

\subsection{Sizes of the simulated cluster remnants}
\label{sec:disc_sizes}

The compactness of U1/UMaIII is an additional consideration in the debate about interpretation of the 
nature of U1/UMaIII that has received less attention than the number of member stars. A
cluster model should reproduce both the observed number of stars and the observed
size at the same epoch. 
A notable result of our simulations is that the remnant clusters are generally
considerably larger than U1/UMaIII, whose observed half-light radius is
$\approx3$~pc \citep{smithDiscoveryFaintestKnown2024}. 
At the epoch $t_\star$, when the number of UNIONS-observable stars matches the
observed one, the half-light radii of our remnants range from $\approx4$ to
$\approx21$~pc (Table~\ref{tab:sims}). Only simulations 2, 4, 6, 14, 17, and 19 are close to the observed size within uncertainties.

The trends are systematic. Clusters without binaries that start with
$r_{\rm h,0}=3$~pc end up with $R_{\rm h}\approx10-21$ pc. Clusters with $f_b=0.5$
or with smaller initial sizes end up more compact, but still typically
$\gtrsim 5$ pc.  This tendency can also be seen in previous studies: 
simulations of \citet{devlinReevaluatingUMa3U12025} started from $r_{\rm h,0}=3$~pc, but the radial distribution of stars shown in their Figure 5 shows that the half-mass radius at the final epoch is $\approx 6-7$ pc and thus  overestimates
the present-day size. In a large suite of the simulations of \citet{Rostami_Shirazi.etal.2025}, started from
a range of initial sizes, only one simulation reaches a size as small as that of
U1/UMaIII (see their Figure~1). This indicates that in most of the models the relaxation processes accompanying cluster disruption result in overheating of the stars and unrealistic final cluster state that does not match the observed size of the system, even if the simulation matches the number of observed stars. 

In our suite, the size matching requirement favors clusters that were
initially compact, had a high initial binary fraction, and/or retained very few black
holes. These are also the configurations that require the \emph{lowest} initial
masses. Models consistent with both constraints are therefore likely to produce
streams closer to our conservative case, or somewhat less massive. 

\subsection{Detectability of the stream and implications for classification}
\label{sec:detectability}

The total stream mass predicted by our models is $\sim 2600-34000\,M_\odot$,
with the smallest mass in the range requiring tuning all model parameters and choices to their most conservative values and is unlikely to be realistic. The expected stream mass is thus more likely to be within the quoted range and is comparable to the initial mass of the
progenitor of GD-1 \citep[$\approx1$--$2\times10^4\,M_\odot$;][]{Webb.Bovy.2019,Gialluca.etal.2021}.
GD-1 lies at a similar heliocentric distance and was detected in the considerably
shallower Gaia DR2 data. Moreover, a search for the U1/UMaIII stream has several
advantages over a blind search: 1) the orbit, and thus the expected stream track, is known \citep{Chen.etal.2026}, 2)
the metallicity and age of the stars are approximately known, which should allow for an efficient color-magnitude matched filter.

The number of observable stream stars is significant even in the vicinity of the cluster remnant (see Fig.~\ref{fig:stream_map}). In the most conservative of our cluster models, the number of observable stream stars is comparable to the number of stars in the remnant within $\pm 0.25^\circ$  around the remnant, while the number of stream stars increases to $\approx 90$ within $\pm 3^\circ$ of the remnant.  
The high density of stream close to the remnant reflects the accelerating mass loss
during the final Gyr before dissolution, when the recently stripped stars have not
yet spread far along the orbit.

It is the predicted stream \emph{mass}, rather than merely its presence, that makes
it a powerful discriminant between the two interpretations. If U1/UMaIII is a
galaxy, its stars are deeply embedded in an extended dark matter subhalo and would be stripped only after the subhalo has lost most of its initial
mass \citep[e.g.,][]{Penarrubia.etal.2008,Errani.etal.2024}. In such a case, the stream would have a total mass comparable to or
smaller than its current stellar mass. This is several times smaller than the number of stream stars expected within a few degrees of the remnant if U1/UMaIII is a cluster, even in the unrealistic most conservative case.
Thus, it should be possible to distinguish between galaxy and star cluster interpretations, even if it is impossible to estimate the total mass of the stream due to high background by modeling the stream mass around the remnant. 

Fortuitously, U1/UMaIII is observed today at very high Galactic latitude where Milky Way contamination is relatively low, and it has a significant proper motion \citep{smithDiscoveryFaintestKnown2024,Cerny.etal.2026b}.  Similarly, much of the expected stream track also occurs in regions with low stellar density, and stream stars should have significant proper motions over large portions of the expected stream track.  With recent high-precision measurements of parallaxes, proper motions, and spectroscopy from Gaia, it should thus be possible to detect or exclude the expected tidal stream from U1/UMaIII. Indeed, after we completed this paper, evidence has emerged that the stellar stream of the most conservative mass is excluded by the observations using Gaia DR4 data \citep{Chandra.Dalal.2026}.

\section{Summary and conclusions}
\label{sec:conclusion}

We presented a suite of models of the observed U1/UMaIII satellite of the Milky Way as a putative star cluster using simulations run with the direct $N$-body code \textsc{PeTar}. We explored a range of assumptions about the stellar
evolution model and the associated retention of compact remnants, the initial binary
fraction, the initial cluster size, the cluster age, the evolution of the Milky Way
potential, and the effect of the LMC. Our main results and conclusions are as
follows.

\begin{enumerate}
\item We show that if U1/UMaIII is a star cluster, the current models of stellar evolution indicate that it must have started with an initial mass of
$\approx 2.6\times10^3-3.4\times10^4\,M_\odot$, i.e., roughly $100-2000$ times its
current stellar mass. Nearly all of this initial mass should reside in a stellar stream along
its orbit.

\item The most conservative smallest stream mass of $\approx 2600\,M_\odot$, requires tuning all model parameters and choices to their most conservative values and is unlikely to be realistic. The expected stream mass is more likely to be within the quoted range. Initial mass even higher than this range (up to $\approx 10^5\,M_\odot$) may be required in models with even larger retained fraction of massive remnants \citep{Rostami_Shirazi.etal.2025}.

\item The initial mass required for the cluster to survive until the present epoch is most sensitive to the treatment of massive stellar
remnants in the adopted stellar evolution model. Clusters evolved with a large number of retained massive black hole remnants resulting from failed supernovae disrupt much faster and thus require a much larger initial mass \citep[cf. also][]{gielesMasslossRatesStar2023,Rostami_Shirazi.etal.2025}. These black holes come to dominate the bound mass and
dramatically accelerate cluster dissolution in the last two billion years before its dissolution.

\item The initial cluster size and the initial binary fraction also strongly affect
the evolution. Compact clusters with initial half-mass radius of $r_{\rm h,0}\lesssim 1$~pc eject the majority, or all, of their black holes
early and subsequently lose mass slowly. Adopting an initial binary fraction of $f_b=0.5$
substantially slows mass loss compared to $f_b=0$ in the simulations with massive black hole remnants, while higher binary fraction speeds up cluster disruption in runs without retained massive remnants. By comparison, the cluster age,
the evolution of the Milky Way potential, and the LMC change the required initial
mass by $\approx 5-30\%$.

\item In all simulations the models predict a significant number of stream stars 
near the remnant. Even in the most conservative models with the smallest initial mass, the number of observable stream stars is comparable to the number of stars in the remnant within $\pm 0.25^\circ$ around it and grows to $\approx 90$  observable stars in the region within $\pm 3^\circ$  along the orbit. In more optimistic cases, observable stream stars reach surface densities of
$\sim10^2-10^3\,\rm deg^{-2}$ and outnumber the bound remnant stars by factors of
$\approx 2-5$ within a few degrees of the remnant. Given the known orbit, available proper motions, and given that streams of
comparable mass such as GD-1 have been detected in shallower data, the stream should
be detectable in current and upcoming survey data if U1/UMaIII is a cluster.

\end{enumerate}

A dark matter-dominated galaxy is expected to produce a stellar stream with a
mass of at most tens of solar masses. Thus, a search for the predicted cluster stream, which is expected to be more massive by orders of magnitude, provides a way to distinguish between cluster and galaxy interpretations of U1/UMaIII. A non-detection of the expected stream would strongly favor the galaxy interpretation. A definitive classification of this kind would have important implications both for our understanding of the formation of the tiniest galaxies and for constraints on dark matter models
\citep[e.g.,][]{May.etal.2025}.
Conversely, if a massive stream is found, its observed properties may provide a useful window into the details of stellar evolution, retained massive remnant fraction and initial size and binary fractions.  

Although in this study we focus specifically on the UNIONS1/Ursa Major III system, the same approach can be applied to other tiny satellites that are old, have orbits
constrained by proper motions, and are located close enough to the Milky Way to
experience strong tides \citep[e.g.,][]{Cerny.etal.2026,Cerny.etal.2026b}. For such systems, the constraints on the stream mass may offer a unique way to distinguish between galaxy and cluster interpretation in cases where traditional methods using velocity dispersion
and metallicity spread measurements do not provide a definitive answer. This approach may become
increasingly valuable as LSST, Roman, and Euclid discover many more such faint
systems near the Milky Way.

\section*{Acknowledgements}

We are grateful to Alex Ji, Will Cerny, Vedant Chandra, Ting Li, Nicolas Garavito Camargo, Rapha\"el Errani, Carl Rodriguez, and the University of Chicago structure formation group for
useful discussions. AK was supported by National Science Foundation grant AST-2408267. The $N$-body simulations were carried out in part using computing resources provided by the  Research Computing Center at the University of Chicago.

This work made use of NumPy \citep{numpy}, SciPy \citep{SciPy}, Matplotlib
\citep{Matplotlib}, Astropy \citep{astropy,astropy.2018,astropy.2022}, Galpy \citep{bovyGalpyPythonLIBRARY2015}, Gala \citep{price-whelanGalaPythonPackage2017}.  We also made
extensive use of the NASA Astrophysics Data System and the arXiv preprint
repository.

Generative AI tools, primarily Claude Opus 5.5, were used as part of the work presented here. AI tools were used to help propose and improve analysis code, refine visualizations of the data, and perform literature search. The AI model results were supervised and checked by the authors at all stages, and the authors take full responsibility for the results. The text of the paper was written by the authors without the use of AI tools. 

\newpage
\section*{Data Availability}

The data used in the plots in this paper and the code that produced them are available on request to the corresponding authors.
The data, simulation pipeline, and analysis code will be made publicly available upon publication of the paper.  
\bibliographystyle{mnras}
\bibliography{references,refs}

@article{wangSlowdownTimetransformedSymplectic2020,
	title = {A slow-down time-transformed symplectic integrator for solving the few-body problem},
	volume = {493},
	issn = {0035-8711},
	url = {https://doi.org/10.1093/mnras/staa480},
	doi = {10.1093/mnras/staa480},
	number = {3},
	urldate = {2026-12-09},
	journal = {Monthly Notices of the Royal Astronomical Society},
	author = {Wang, Long and Nitadori, Keigo and Makino, Junichiro},
	month = apr,
	year = {2020},
	pages = {3398--3411},
}

@article{vandermarelM31VELOCITYVECTOR2012,
	title = {{THE} {M31} {VELOCITY} {VECTOR}. {III}. {FUTURE} {MILKY} {WAY} {M31}–{M33} {ORBITAL} {EVOLUTION}, {MERGING}, {AND} {FATE} {OF} {THE} {SUN}},
	volume = {753},
	issn = {0004-637X},
	url = {https://doi.org/10.1088/0004-637X/753/1/9},
	doi = {10.1088/0004-637X/753/1/9},
	language = {en},
	number = {1},
	urldate = {2026-12-09},
	journal = {The Astrophysical Journal},
	publisher = {The American Astronomical Society},
	author = {van der Marel, Roeland P. and Besla, Gurtina and Cox, T. J. and Sohn, Sangmo Tony and Anderson, Jay},
	month = jun,
	year = {2012},
	pages = {9},
}

@article{price-whelanGalaPythonPackage2017,
	title = {Gala: {A} {Python} package for galactic dynamics},
	volume = {2},
	issn = {2475-9066},
	shorttitle = {Gala},
	url = {https://joss.theoj.org/papers/10.21105/joss.00388},
	doi = {10.21105/joss.00388},
	language = {en},
	number = {18},
	urldate = {2026-12-04},
	journal = {Journal of Open Source Software},
	author = {Price-Whelan, Adrian M.},
	month = oct,
	year = {2017},
	pages = {388},
}

@article{schlaflyMEASURINGREDDENINGSLOAN2011,
	title = {{MEASURING} {REDDENING} {WITH} {SLOAN} {DIGITAL} {SKY} {SURVEY} {S}℡{LAR} {SPECTRA} {AND} {RECALIBRATING} {SFD}},
	volume = {737},
	issn = {0004-637X},
	url = {https://doi.org/10.1088/0004-637X/737/2/103},
	doi = {10.1088/0004-637X/737/2/103},
	language = {en},
	number = {2},
	urldate = {2026-11-28},
	journal = {The Astrophysical Journal},
	publisher = {The American Astronomical Society},
	author = {Schlafly, Edward F. and Finkbeiner, Douglas P.},
	month = aug,
	year = {2011},
	pages = {103},
}

@article{schonrichLocalKinematicsLocal2010,
	title = {Local kinematics and the local standard of rest},
	volume = {403},
	issn = {0035-8711},
	url = {https://scixplorer.org/abs/2010MNRAS.403.1829S},
	doi = {10.1111/j.1365-2966.2010.16253.x},
	urldate = {2026-11-28},
	journal = {Monthly Notices of the Royal Astronomical Society},
	publisher = {OUP},
	author = {Schönrich, Ralph and Binney, James and Dehnen, Walter},
	month = apr,
	year = {2010},
	note = {ADS Bibcode: 2010MNRAS.403.1829S},
	pages = {1829--1833},
}

@article{zentnerHaloSubstructurePower2003,
	title = {Halo {Substructure} and the {Power} {Spectrum}},
	volume = {598},
	issn = {0004-637X},
	url = {https://scixplorer.org/abs/2003ApJ...598...49Z},
	doi = {10.1086/378797},
	urldate = {2026-11-28},
	journal = {The Astrophysical Journal},
	publisher = {IOP},
	author = {Zentner, Andrew R. and Bullock, James S.},
	month = nov,
	year = {2003},
	note = {ADS Bibcode: 2003ApJ...598...49Z},
	pages = {49--72},
}

@article{casertanoCoreRadiusDensity1985,
	title = {Core radius and density measurements in {N}-body experiments {Connections} with theoretical and observational definitions},
	volume = {298},
	issn = {0004-637X},
	url = {https://scixplorer.org/abs/1985ApJ...298...80C},
	doi = {10.1086/163589},
	urldate = {2026-11-28},
	journal = {The Astrophysical Journal},
	publisher = {IOP},
	author = {Casertano, S. and Hut, P.},
	month = nov,
	year = {1985},
	note = {ADS Bibcode: 1985ApJ...298...80C},
	pages = {80--94},
}

@inproceedings{offnerOriginEvolutionMultiple2023,
	title = {The {Origin} and {Evolution} of {Multiple} {Star} {Systems}},
	url = {https://aspbooks.org/a/volumes/article_details/?paper_id=40752},
	doi = {10.26624/LSUL6799},
	urldate = {2026-11-28},
	author = {Offner, S. S. R. and Moe, M. and Kratter, K. M. and Sadavoy, S. I. and Jensen, E. L. N. and Tobin, J. J.},
	month = apr,
	year = {2023},
	pages = {275--315},
}

@article{hernquistAnalyticalModelSpherical1990,
	title = {An {Analytical} {Model} for {Spherical} {Galaxies} and {Bulges}},
	volume = {356},
	issn = {0004-637X},
	url = {https://scixplorer.org/abs/1990ApJ...356..359H},
	doi = {10.1086/168845},
	urldate = {2026-11-26},
	journal = {The Astrophysical Journal},
	publisher = {IOP},
	author = {Hernquist, Lars},
	month = jun,
	year = {1990},
	note = {ADS Bibcode: 1990ApJ...356..359H},
	pages = {359},
}

@article{garavito-camargoHuntingDarkMatter2019,
	title = {Hunting for the {Dark} {Matter} {Wake} {Induced} by the {Large} {Magellanic} {Cloud}},
	volume = {884},
	issn = {0004-637X},
	url = {https://scixplorer.org/abs/2019ApJ...884...51G},
	doi = {10.3847/1538-4357/ab32eb},
	urldate = {2026-11-26},
	journal = {The Astrophysical Journal},
	publisher = {IOP},
	author = {Garavito-Camargo, Nicolas and Besla, Gurtina and Laporte, Chervin F. P. and Johnston, Kathryn V. and Gómez, Facundo A. and Watkins, Laura L.},
	month = oct,
	year = {2019},
	note = {ADS Bibcode: 2019ApJ...884...51G},
	pages = {51},
}

@article{miyamotoThreeDimensionalModelsDistribution1975,
	title = {Three-{Dimensional} {Models} for the {Distribution} of {Mass} in {Galaxies}},
	volume = {27},
	issn = {0004-6264},
	url = {https://scixplorer.org/abs/1975PASJ...27..533M},
	doi = {10.1093/pasj/27.4.533},
	urldate = {2026-11-24},
	journal = {Publications of the Astronomical Society of Japan},
	publisher = {OUP},
	author = {Miyamoto, M. and Nagai, R.},
	month = dec,
	year = {1975},
	note = {ADS Bibcode: 1975PASJ...27..533M},
	pages = {533--543},
}

@article{aghanimPlanck2018Results2020,
	title = {Planck 2018 results - {VI}. {Cosmological} parameters},
	volume = {641},
	copyright = {© ESO 2020},
	issn = {0004-6361, 1432-0746},
	url = {https://www.aanda.org/articles/aa/abs/2020/09/aa33910-18/aa33910-18.html},
	doi = {10.1051/0004-6361/201833910},
	language = {en},
	urldate = {2026-11-24},
	journal = {Astronomy \& Astrophysics},
	publisher = {EDP Sciences},
	author = {Aghanim, N. and Akrami, Y. and Ashdown, M. and Aumont, J. and Baccigalupi, C. and Ballardini, M. and Banday, A. J. and Barreiro, R. B. and Bartolo, N. and Basak, S. and Battye, R. and Benabed, K. and Bernard, J.-P. and Bersanelli, M. and Bielewicz, P. and Bock, J. J. and Bond, J. R. and Borrill, J. and Bouchet, F. R. and Boulanger, F. and Bucher, M. and Burigana, C. and Butler, R. C. and Calabrese, E. and Cardoso, J.-F. and Carron, J. and Challinor, A. and Chiang, H. C. and Chluba, J. and Colombo, L. P. L. and Combet, C. and Contreras, D. and Crill, B. P. and Cuttaia, F. and Bernardis, P. de and Zotti, G. de and Delabrouille, J. and Delouis, J.-M. and Valentino, E. Di and Diego, J. M. and Doré, O. and Douspis, M. and Ducout, A. and Dupac, X. and Dusini, S. and Efstathiou, G. and Elsner, F. and Enßlin, T. A. and Eriksen, H. K. and Fantaye, Y. and Farhang, M. and Fergusson, J. and Fernandez-Cobos, R. and Finelli, F. and Forastieri, F. and Frailis, M. and Fraisse, A. A. and Franceschi, E. and Frolov, A. and Galeotta, S. and Galli, S. and Ganga, K. and Génova-Santos, R. T. and Gerbino, M. and Ghosh, T. and González-Nuevo, J. and Górski, K. M. and Gratton, S. and Gruppuso, A. and Gudmundsson, J. E. and Hamann, J. and Handley, W. and Hansen, F. K. and Herranz, D. and Hildebrandt, S. R. and Hivon, E. and Huang, Z. and Jaffe, A. H. and Jones, W. C. and Karakci, A. and Keihänen, E. and Keskitalo, R. and Kiiveri, K. and Kim, J. and Kisner, T. S. and Knox, L. and Krachmalnicoff, N. and Kunz, M. and Kurki-Suonio, H. and Lagache, G. and Lamarre, J.-M. and Lasenby, A. and Lattanzi, M. and Lawrence, C. R. and Jeune, M. Le and Lemos, P. and Lesgourgues, J. and Levrier, F. and Lewis, A. and Liguori, M. and Lilje, P. B. and Lilley, M. and Lindholm, V. and López-Caniego, M. and Lubin, P. M. and Ma, Y.-Z. and Macías-Pérez, J. F. and Maggio, G. and Maino, D. and Mandolesi, N. and Mangilli, A. and Marcos-Caballero, A. and Maris, M. and Martin, P. G. and Martinelli, M. and Martínez-González, E. and Matarrese, S. and Mauri, N. and McEwen, J. D. and Meinhold, P. R. and Melchiorri, A. and Mennella, A. and Migliaccio, M. and Millea, M. and Mitra, S. and Miville-Deschênes, M.-A. and Molinari, D. and Montier, L. and Morgante, G. and Moss, A. and Natoli, P. and Nørgaard-Nielsen, H. U. and Pagano, L. and Paoletti, D. and Partridge, B. and Patanchon, G. and Peiris, H. V. and Perrotta, F. and Pettorino, V. and Piacentini, F. and Polastri, L. and Polenta, G. and Puget, J.-L. and Rachen, J. P. and Reinecke, M. and Remazeilles, M. and Renzi, A. and Rocha, G. and Rosset, C. and Roudier, G. and Rubiño-Martín, J. A. and Ruiz-Granados, B. and Salvati, L. and Sandri, M. and Savelainen, M. and Scott, D. and Shellard, E. P. S. and Sirignano, C. and Sirri, G. and Spencer, L. D. and Sunyaev, R. and Suur-Uski, A.-S. and Tauber, J. A. and Tavagnacco, D. and Tenti, M. and Toffolatti, L. and Tomasi, M. and Trombetti, T. and Valenziano, L. and Valiviita, J. and Tent, B. Van and Vibert, L. and Vielva, P. and Villa, F. and Vittorio, N. and Wandelt, B. D. and Wehus, I. K. and White, M. and White, S. D. M. and Zacchei, A. and Zonca, A.},
	month = sep,
	year = {2020},
	pages = {A6},
}

@article{vandermarelTHIRDEPOCHMAGELLANICCLOUD2013,
	title = {{THIRD}-{EPOCH} {MAGELLANIC} {CLOUD} {PROPER} {MOTIONS}. {II}. {THE} {LARGE} {MAGELLANIC} {CLOUD} {ROTATION} {FIELD} {IN} {THREE} {DIMENSIONS}},
	volume = {781},
	issn = {0004-637X},
	url = {https://doi.org/10.1088/0004-637X/781/2/121},
	doi = {10.1088/0004-637X/781/2/121},
	language = {en},
	number = {2},
	urldate = {2026-11-17},
	journal = {The Astrophysical Journal},
	publisher = {The American Astronomical Society},
	author = {van der Marel, Roeland P. and Kallivayalil, Nitya},
	month = jan,
	year = {2013},
	pages = {121},
}

@article{pietrzynskiDistanceLargeMagellanic2019,
	title = {A distance to the {Large} {Magellanic} {Cloud} that is precise to one per cent},
	volume = {567},
	issn = {0028-0836},
	url = {https://ui.adsabs.harvard.edu/abs/2019Natur.567..200P},
	doi = {10.1038/s41586-019-0999-4},
	urldate = {2026-11-17},
	journal = {Nature},
	publisher = {Springer},
	author = {Pietrzyński, G. and Graczyk, D. and Gallenne, A. and Gieren, W. and Thompson, I. B. and Pilecki, B. and Karczmarek, P. and Górski, M. and Suchomska, K. and Taormina, M. and Zgirski, B. and Wielgórski, P. and Kołaczkowski, Z. and Konorski, P. and Villanova, S. and Nardetto, N. and Kervella, P. and Bresolin, F. and Kudritzki, R. P. and Storm, J. and Smolec, R. and Narloch, W.},
	month = mar,
	year = {2019},
	note = {ADS Bibcode: 2019Natur.567..200P},
	pages = {200--203},
}

@article{banerjeeBSEStarTrackImplementations2020,
	title = {{BSE} versus {StarTrack}: {Implementations} of new wind, remnant-formation, and natal-kick schemes in {NBODY7} and their astrophysical consequences},
	volume = {639},
	copyright = {https://www.edpsciences.org/en/authors/copyright-and-licensing},
	issn = {0004-6361, 1432-0746},
	shorttitle = {{BSE} versus {StarTrack}},
	url = {https://www.aanda.org/10.1051/0004-6361/201935332},
	doi = {10.1051/0004-6361/201935332},
	language = {en},
	urldate = {2026-05-14},
	journal = {Astronomy \& Astrophysics},
	author = {Banerjee, S. and Belczynski, K. and Fryer, C. L. and Berczik, P. and Hurley, J. R. and Spurzem, R. and Wang, L.},
	month = jul,
	year = {2020},
	pages = {A41},
}

@article{baumgardtDynamicalEvolutionStar2003,
	title = {Dynamical evolution of star clusters in tidal fields},
	volume = {340},
	issn = {0035-8711},
	url = {https://doi.org/10.1046/j.1365-8711.2003.06286.x},
	doi = {10.1046/j.1365-8711.2003.06286.x},
	number = {1},
	urldate = {2026-10-18},
	journal = {Monthly Notices of the Royal Astronomical Society},
	author = {Baumgardt, Holger and Makino, Junichiro},
	month = mar,
	year = {2003},
	pages = {227--246},
}

@article{kupperMassSegregationFractal2011,
	title = {Mass segregation and fractal substructure in young massive clusters – {I}. {The} {McLuster} code and method calibration},
	volume = {417},
	issn = {0035-8711},
	url = {https://doi.org/10.1111/j.1365-2966.2011.19412.x},
	doi = {10.1111/j.1365-2966.2011.19412.x},
	number = {3},
	urldate = {2026-10-17},
	journal = {Monthly Notices of the Royal Astronomical Society},
	author = {Küpper, Andreas H. W. and Maschberger, Thomas and Kroupa, Pavel and Baumgardt, Holger},
	month = nov,
	year = {2011},
	pages = {2300--2317},
}

@article{kingStructureStarClusters1962,
	title = {The structure of star clusters. {I}. an empirical density law},
	volume = {67},
	issn = {00046256},
	url = {http://adsabs.harvard.edu/cgi-bin/bib_query?1962AJ.....67..471K},
	doi = {10.1086/108756},
	language = {en},
	urldate = {2026-10-17},
	journal = {The Astronomical Journal},
	author = {King, Ivan},
	month = oct,
	year = {1962},
	pages = {471},
}

@article{beslaOrbitalDynamicsLMC2026,
	title = {The orbital dynamics of the {LMC} and {SMC} about the {Milky} {Way}},
	volume = {34},
	issn = {1432-0754},
	url = {https://doi.org/10.1007/s00159-026-00170-1},
	doi = {10.1007/s00159-026-00170-1},
	language = {en},
	number = {1},
	urldate = {2026-09-29},
	journal = {The Astronomy and Astrophysics Review},
	author = {Besla, Gurtina and Kallivayalil, Nitya},
	month = sep,
	year = {2026},
	pages = {6},
}

@article{smithDiscoveryFaintestKnown2024,
	title = {The {Discovery} of the {Faintest} {Known} {Milky} {Way} {Satellite} {Using} {UNIONS}},
	volume = {961},
	issn = {0004-637X},
	url = {https://ui.adsabs.harvard.edu/abs/2024ApJ...961...92S},
	doi = {10.3847/1538-4357/ad0d9f},
	urldate = {2025-10-31},
	journal = {The Astrophysical Journal},
	publisher = {IOP},
	author = {Smith, Simon E. T. and Cerny, William and Hayes, Christian R. and Sestito, Federico and Jensen, Jaclyn and McConnachie, Alan W. and Geha, Marla and Navarro, Julio F. and Li, Ting S. and Cuillandre, Jean-Charles and Errani, Raphaël and Chambers, Ken and Gwyn, Stephen and Hammer, Francois and Hudson, Michael J. and Magnier, Eugene and Martin, Nicolas},
	month = jan,
	year = {2024},
	note = {ADS Bibcode: 2024ApJ...961...92S},
	pages = {92},
}

@misc{devlinReevaluatingUMa3U12025,
	title = {Reevaluating {UMa3}/{U1}: star cluster or the smallest known galaxy?},
	shorttitle = {Reevaluating {UMa3}/{U1}},
	url = {http://arxiv.org/abs/2504.21301},
	doi = {10.48550/arXiv.2504.21301},
	urldate = {2025-10-31},
	publisher = {arXiv},
	author = {Devlin, Scot and Baumgardt, Holger and Sweet, Sarah M.},
	month = may,
	year = {2025},
	note = {arXiv:2504.21301 [astro-ph]},
}

@article{hurleyComprehensiveAnalyticFormulae2000,
	title = {Comprehensive analytic formulae for stellar evolution as a function of mass and metallicity},
	volume = {315},
	issn = {0035-8711, 1365-2966},
	url = {http://arxiv.org/abs/astro-ph/0001295},
	doi = {10.1046/j.1365-8711.2000.03426.x},
	number = {3},
	urldate = {2026-05-15},
	journal = {Monthly Notices of the Royal Astronomical Society},
	author = {Hurley, J. R. and Pols, O. R. and Tout, C. A.},
	month = jul,
	year = {2000},
	note = {arXiv:astro-ph/0001295},
	pages = {543--569},
}

@article{bullockTracingGalaxyFormation2005,
	title = {Tracing {Galaxy} {Formation} with {Stellar} {Halos}. {I}. {Methods}},
	volume = {635},
	issn = {0004-637X},
	url = {https://iopscience.iop.org/article/10.1086/497422},
	doi = {10.1086/497422},
	language = {en},
	number = {2},
	urldate = {2026-06-02},
	journal = {The Astrophysical Journal},
	publisher = {IOP Publishing},
	author = {Bullock, James S. and Johnston, Kathryn V.},
	month = dec,
	year = {2005},
	pages = {931},
}

@article{bovyGalpyPythonLIBRARY2015,
	title = {galpy: {A} python {LIBRARY} {FOR} {GALACTIC} {DYNAMICS}},
	volume = {216},
	issn = {0067-0049},
	shorttitle = {galpy},
	url = {https://doi.org/10.1088/0067-0049/216/2/29},
	doi = {10.1088/0067-0049/216/2/29},
	language = {en},
	number = {2},
	urldate = {2026-06-02},
	journal = {The Astrophysical Journal Supplement Series},
	publisher = {The American Astronomical Society},
	author = {Bovy, Jo},
	month = feb,
	year = {2015},
	pages = {29},
}

@article{gomezIdentificationMergerDebris2010,
	title = {On the identification of merger debris in the {Gaia} era},
	volume = {408},
	issn = {0035-8711},
	url = {https://ui.adsabs.harvard.edu/abs/2010MNRAS.408..935G},
	doi = {10.1111/j.1365-2966.2010.17225.x},
	urldate = {2026-06-02},
	journal = {Monthly Notices of the Royal Astronomical Society},
	publisher = {OUP},
	author = {Gómez, Facundo A. and Helmi, Amina and Brown, Anthony G. A. and Li, Yang-Shyang},
	month = oct,
	year = {2010},
	note = {ADS Bibcode: 2010MNRAS.408..935G},
	pages = {935--946},
}

@article{wechslerConcentrationsDarkHalos2002,
	title = {Concentrations of {Dark} {Halos} from {Their} {Assembly} {Histories}},
	volume = {568},
	issn = {0004-637X},
	url = {https://ui.adsabs.harvard.edu/abs/2002ApJ...568...52W},
	doi = {10.1086/338765},
	urldate = {2026-06-02},
	journal = {The Astrophysical Journal},
	publisher = {IOP},
	author = {Wechsler, Risa H. and Bullock, James S. and Primack, Joel R. and Kravtsov, Andrey V. and Dekel, Avishai},
	month = mar,
	year = {2002},
	note = {ADS Bibcode: 2002ApJ...568...52W},
	pages = {52--70},
}

@article{baumgardtEvidenceBottomlightInitial2023,
	title = {Evidence for a bottom-light initial mass function in massive star clusters},
	volume = {521},
	issn = {0035-8711, 1365-2966},
	url = {http://arxiv.org/abs/2303.01636},
	doi = {10.1093/mnras/stad631},
	number = {3},
	urldate = {2026-05-16},
	journal = {Monthly Notices of the Royal Astronomical Society},
	author = {Baumgardt, Holger and Henault-Brunet, Vincent and Dickson, Nolan and Sollima, Antonio},
	month = mar,
	year = {2023},
	note = {arXiv:2303.01636 [astro-ph.GA]},
	pages = {3991--4008},
}

@article{hurleyEvolutionBinaryStars2002,
	title = {Evolution of binary stars and the effect of tides on binary populations},
	volume = {329},
	issn = {0035-8711},
	url = {https://ui.adsabs.harvard.edu/abs/2002MNRAS.329..897H},
	doi = {10.1046/j.1365-8711.2002.05038.x},
	urldate = {2026-05-15},
	journal = {Monthly Notices of the Royal Astronomical Society},
	publisher = {OUP},
	author = {Hurley, Jarrod R. and Tout, Christopher A. and Pols, Onno R.},
	month = feb,
	year = {2002},
	note = {ADS Bibcode: 2002MNRAS.329..897H},
	pages = {897--928},
}

@article{gielesMasslossRatesStar2023,
	title = {The mass-loss rates of star clusters with stellar-mass black holes: implications for the globular cluster mass function},
	volume = {522},
	issn = {0035-8711},
	shorttitle = {The mass-loss rates of star clusters with stellar-mass black holes},
	url = {https://ui.adsabs.harvard.edu/abs/2023MNRAS.522.5340G},
	doi = {10.1093/mnras/stad1287},
	urldate = {2026-05-01},
	journal = {Monthly Notices of the Royal Astronomical Society},
	publisher = {OUP},
	author = {Gieles, Mark and Gnedin, Oleg Y.},
	month = jul,
	year = {2023},
	note = {ADS Bibcode: 2023MNRAS.522.5340G},
	pages = {5340--5357},
}

@article{wangPeTarHighperformanceNbody2020,
	title = {{PeTar}: a high-performance {N}-body code for modeling massive collisional stellar systems},
	volume = {497},
	issn = {0035-8711, 1365-2966},
	shorttitle = {{PeTar}},
	url = {http://arxiv.org/abs/2006.16560},
	doi = {10.1093/mnras/staa1915},
	number = {1},
	urldate = {2025-12-17},
	journal = {Monthly Notices of the Royal Astronomical Society},
	author = {Wang, Long and Iwasawa, Masaki and Nitadori, Keigo and Makino, Junichiro},
	month = sep,
	year = {2020},
	note = {arXiv:2006.16560 [astro-ph]},
	pages = {536--555},
}

@article{wangNbody6++gpuReadyGravitational2015,
	title = {nbody6++gpu: ready for the gravitational million-body problem},
	volume = {450},
	issn = {0035-8711},
	shorttitle = {nbody6++gpu},
	url = {https://doi.org/10.1093/mnras/stv817},
	doi = {10.1093/mnras/stv817},
	number = {4},
	urldate = {2025-12-09},
	journal = {Monthly Notices of the Royal Astronomical Society},
	author = {Wang, Long and Spurzem, Rainer and Aarseth, Sverre and Nitadori, Keigo and Berczik, Peter and Kouwenhoven, M. B. N. and Naab, Thorsten},
	month = jul,
	year = {2015},
	pages = {4070--4080},
}

@article{chandrasekharDynamicalFrictionGeneral1943,
	title = {Dynamical {Friction}. {I}. {General} {Considerations}: the {Coefficient} of {Dynamical} {Friction}.},
	volume = {97},
	issn = {0004-637X},
	shorttitle = {Dynamical {Friction}. {I}. {General} {Considerations}},
	url = {https://ui.adsabs.harvard.edu/abs/1943ApJ....97..255C},
	doi = {10.1086/144517},
	urldate = {2024-12-06},
	journal = {The Astrophysical Journal},
	publisher = {IOP},
	author = {Chandrasekhar, S.},
	month = mar,
	year = {1943},
	note = {ADS Bibcode: 1943ApJ....97..255C},
	pages = {255},
}

@article{Hobbs.etal.2005,
  author        = {{Hobbs}, G. and {Lorimer}, D.~R. and {Lyne}, A.~G. and
                   {Kramer}, M.},
  title         = {{A statistical study of 233 pulsar proper motions}},
  journal       = {\mnras},
  year          = {2005},
  volume        = {360},
  number        = {3},
  pages         = {974--992},
  doi           = {10.1111/j.1365-2966.2005.09087.x},
  archivePrefix = {arXiv},
  eprint        = {astro-ph/0504584},
  primaryClass  = {astro-ph},
}

@article{Janka.2013,
  author        = {{Janka}, Hans-Thomas},
  title         = {{Explosion Mechanisms of Core-Collapse Supernovae}},
  journal       = {Annual Review of Earth and Planetary Sciences},
  year          = {2012},
  volume        = {50},
  pages         = {107--164},
  doi           = {10.1146/annurev-earth-101211-124125},
  archivePrefix = {arXiv},
  eprint        = {1206.2503},
  primaryClass  = {astro-ph.SR},
  note          = {Reviews the neutrino-driven explosion mechanism and
                   kick origins; discusses zero-kick direct collapse.},
}

@article{OConnor.Ott.2011,
  author        = {{O'Connor}, Evan and {Ott}, Christian~D.},
  title         = {{Black Hole Formation in Failing Core-Collapse Supernovae}},
  journal       = {\apj},
  year          = {2011},
  volume        = {730},
  number        = {2},
  pages         = {70},
  doi           = {10.1088/0004-637X/730/2/70},
  archivePrefix = {arXiv},
  eprint        = {1010.5550},
  primaryClass  = {astro-ph.HE},
}

@article{Smartt.etal.2009,
  author        = {{Smartt}, Stephen~J. and {Eldridge}, John~J. and
                   {Crockett}, R.~M. and {Maund}, J.~R.},
  title         = {{The death of massive stars -- I. Observational constraints
                    on the progenitors of Type II-P supernovae}},
  journal       = {\mnras},
  year          = {2009},
  volume        = {395},
  number        = {3},
  pages         = {1409--1437},
  doi           = {10.1111/j.1365-2966.2009.14506.x},
  archivePrefix = {arXiv},
  eprint        = {0809.0403},
  primaryClass  = {astro-ph},
}

@article{Gerke.etal.2015,
  author        = {{Gerke}, Jill~R. and {Kochanek}, Christopher~S. and
                   {Stanek}, Krzysztof~Z.},
  title         = {{The Search for Failed Supernovae with the Large Binocular
                    Telescope: First Candidates}},
  journal       = {\mnras},
  year          = {2015},
  volume        = {450},
  number        = {3},
  pages         = {3289--3305},
  doi           = {10.1093/mnras/stv776},
  archivePrefix = {arXiv},
  eprint        = {1411.1761},
  primaryClass  = {astro-ph.SR},
}

@article{Adams.etal.2017,
  author        = {{Adams}, Scott~M. and {Kochanek}, Christopher~S. and
                   {Gerke}, Jill~R. and {Stanek}, Krzysztof~Z. and {Dai}, Xinyu},
  title         = {{The Search for Failed Supernovae with the Large Binocular
                    Telescope: Confirmation of a Disappearing Star}},
  journal       = {\mnras},
  year          = {2017},
  volume        = {468},
  number        = {4},
  pages         = {4968--4981},
  doi           = {10.1093/mnras/stx816},
  archivePrefix = {arXiv},
  eprint        = {1609.01283},
  primaryClass  = {astro-ph.SR},
}

@ARTICLE{Fryer.etal.2012,
       author = {{Fryer}, Chris L. and {Belczynski}, Krzysztof and {Wiktorowicz}, Grzegorz and {Dominik}, Michal and {Kalogera}, Vicky and {Holz}, Daniel E.},
        title = "{Compact Remnant Mass Function: Dependence on the Explosion Mechanism and Metallicity}",
      journal = {\apj},
         year = 2012,
        month = apr,
       volume = {749},
       number = {1},
          eid = {91},
        pages = {91},
          doi = {10.1088/0004-637X/749/1/91},
archivePrefix = {arXiv},
       eprint = {1110.1726},
 primaryClass = {astro-ph.SR},
       adsurl = {https://ui.adsabs.harvard.edu/abs/2012ApJ...749...91F}
}

@ARTICLE{May.etal.2025,
       author = {{May}, Simon and {Dalal}, Neal and {Kravtsov}, Andrey},
        title = "{Updated bounds on ultra-light dark matter from the tiniest galaxies}",
      journal = {arXiv e-prints},
         year = 2025,
        month = sep,
          eid = {arXiv:2509.02781},
        pages = {arXiv:2509.02781},
          doi = {10.48550/arXiv.2509.02781},
archivePrefix = {arXiv},
       eprint = {2509.02781},
 primaryClass = {astro-ph.CO},
       adsurl = {https://scixplorer.org/abs/2025arXiv250902781M}
}

@ARTICLE{Baumgardt.etal.2022,
       author = {{Baumgardt}, H. and {Faller}, J. and {Meinhold}, N. and {McGovern-Greco}, C. and {Hilker}, M.},
        title = "{Stellar mass segregation as separating classifier between globular clusters and ultrafaint dwarf galaxies}",
      journal = {\mnras},
         year = 2022,
        month = mar,
       volume = {510},
       number = {3},
        pages = {3531-3545},
          doi = {10.1093/mnras/stab3629},
archivePrefix = {arXiv},
       eprint = {2112.04689},
 primaryClass = {astro-ph.GA},
       adsurl = {https://scixplorer.org/abs/2022MNRAS.510.3531B}
}

@ARTICLE{Errani.etal.2024,
       author = {{Errani}, Rapha{\"e}l and {Navarro}, Julio F. and {Smith}, Simon E.~T. and {McConnachie}, Alan W.},
        title = "{Ursa Major III/UNIONS 1: The Darkest Galaxy Ever Discovered?}",
      journal = {\apj},
         year = 2024,
        month = apr,
       volume = {965},
       number = {1},
          eid = {20},
        pages = {20},
          doi = {10.3847/1538-4357/ad2267},
archivePrefix = {arXiv},
       eprint = {2311.10134},
 primaryClass = {astro-ph.GA},
       adsurl = {https://scixplorer.org/abs/2024ApJ...965...20E}
}

@ARTICLE{Rostami_Shirazi.etal.2025,
       author = {{Rostami-Shirazi}, Ali and {Haghi}, Hosein and {Zonoozi}, Akram Hasani and {Kroupa}, Pavel},
        title = "{Dark Star Clusters or Ultrafaint Dwarf Galaxies? Revisiting UMa3/U1}",
      journal = {\apjl},
         year = 2025,
        month = aug,
       volume = {989},
       number = {1},
          eid = {L14},
        pages = {L14},
          doi = {10.3847/2041-8213/adf320},
archivePrefix = {arXiv},
       eprint = {2508.10543},
 primaryClass = {astro-ph.GA},
       adsurl = {https://scixplorer.org/abs/2025ApJ...989L..14R}
}

@ARTICLE{Dalal.Kravtsov.2022,
       author = {{Dalal}, Neal and {Kravtsov}, Andrey},
        title = "{Excluding fuzzy dark matter with sizes and stellar kinematics of ultrafaint dwarf galaxies}",
      journal = {\prd},
         year = 2022,
        month = sep,
       volume = {106},
       number = {6},
          eid = {063517},
        pages = {063517},
          doi = {10.1103/PhysRevD.106.063517},
archivePrefix = {arXiv},
       eprint = {2203.05750},
 primaryClass = {astro-ph.CO},
       adsurl = {https://scixplorer.org/abs/2022PhRvD.106f3517D}
}

@ARTICLE{Esteban.etal.2024,
       author = {{Esteban}, Ivan and {Peter}, Annika H.~G. and {Kim}, Stacy Y.},
        title = "{Milky Way satellite velocities reveal the dark matter power spectrum at small scales}",
      journal = {\prd},
         year = 2024,
        month = dec,
       volume = {110},
       number = {12},
          eid = {123013},
        pages = {123013},
          doi = {10.1103/PhysRevD.110.123013},
archivePrefix = {arXiv},
       eprint = {2306.04674},
 primaryClass = {astro-ph.CO},
       adsurl = {https://scixplorer.org/abs/2024PhRvD.110l3013E}
}

@ARTICLE{Dekker.Kravtsov.2025,
       author = {{Dekker}, Ariane and {Kravtsov}, Andrey},
        title = "{Constraints on blue and red tilted primordial power spectra using dwarf galaxy properties}",
      journal = {\prd},
         year = 2025,
        month = mar,
       volume = {111},
       number = {6},
          eid = {063516},
        pages = {063516},
          doi = {10.1103/PhysRevD.111.063516},
archivePrefix = {arXiv},
       eprint = {2407.04198},
 primaryClass = {astro-ph.CO},
       adsurl = {https://scixplorer.org/abs/2025PhRvD.111f3516D}
}

@ARTICLE{Nadler.etal.2021,
       author = {{Nadler}, E.~O. and {Drlica-Wagner}, A. and {Bechtol}, K. and {Mau}, S. and {Wechsler}, R.~H. and {Gluscevic}, V. and {Boddy}, K. and {Pace}, A.~B. and {Li}, T.~S. and {McNanna}, M. and et al.},
        title = "{Constraints on Dark Matter Properties from Observations of Milky Way Satellite Galaxies}",
      journal = {\prl},
         year = 2021,
        month = mar,
       volume = {126},
       number = {9},
          eid = {091101},
        pages = {091101},
          doi = {10.1103/PhysRevLett.126.091101},
archivePrefix = {arXiv},
       eprint = {2008.00022},
 primaryClass = {astro-ph.CO},
       adsurl = {https://scixplorer.org/abs/2021PhRvL.126i1101N}
}

@ARTICLE{Webb.Bovy.2019,
       author = {{Webb}, Jeremy J. and {Bovy}, Jo},
        title = "{Searching for the GD-1 stream progenitor in Gaia DR2 with direct N-body simulations}",
      journal = {\mnras},
         year = 2019,
        month = jun,
       volume = {485},
       number = {4},
        pages = {5929-5938},
          doi = {10.1093/mnras/stz867},
archivePrefix = {arXiv},
       eprint = {1811.07022},
 primaryClass = {astro-ph.GA},
       adsurl = {https://scixplorer.org/abs/2019MNRAS.485.5929W}
}

@ARTICLE{Gialluca.etal.2021,
       author = {{Gialluca}, Megan T. and {Naidu}, Rohan P. and {Bonaca}, Ana},
        title = "{Velocity Dispersion of the GD-1 Stellar Stream}",
      journal = {\apjl},
         year = 2021,
        month = apr,
       volume = {911},
       number = {2},
          eid = {L32},
        pages = {L32},
          doi = {10.3847/2041-8213/abf491},
archivePrefix = {arXiv},
       eprint = {2011.12963},
 primaryClass = {astro-ph.GA},
       adsurl = {https://scixplorer.org/abs/2021ApJ...911L..32G}
}

@ARTICLE{Cerny.etal.2026,
       author = {{Cerny}, William and {Li}, Ting S. and {Pace}, Andrew B. and {Simon}, Joshua D. and {Geha}, Marla and {Ji}, Alexander P. and {Drlica-Wagner}, Alex and {Bruce}, Jordan and {Gnedin}, Oleg Y. and {Bell}, Eric F. and et al.},
        title = "{A Chemodynamical Census of the Milky Way's Ultra-Faint Compact Satellites. I. A First Population-Level Look at the Internal Kinematics and Metallicities of 19 Extremely-Low-Mass Halo Stellar Systems}",
      journal = {arXiv e-prints},
         year = 2026,
        month = feb,
          eid = {arXiv:2602.17652},
        pages = {arXiv:2602.17652},
          doi = {10.48550/arXiv.2602.17652},
archivePrefix = {arXiv},
       eprint = {2602.17652},
 primaryClass = {astro-ph.GA},
       adsurl = {https://scixplorer.org/abs/2026arXiv260217652C}
}

@ARTICLE{Chen.etal.2026,
       author = {{Chen}, Yingtian and {Gnedin}, Oleg Y. and {Price-Whelan}, Adrian M.},
        title = "{StarStream on Gaia: Stream Discovery and Mass-loss Rate of Globular Clusters}",
      journal = {\apjs},
         year = 2026,
        month = apr,
       volume = {283},
       number = {2},
          eid = {60},
        pages = {60},
          doi = {10.3847/1538-4365/ae471f},
archivePrefix = {arXiv},
       eprint = {2510.14924},
 primaryClass = {astro-ph.GA},
       adsurl = {https://scixplorer.org/abs/2026ApJS..283...60C}
}

@ARTICLE{Cerny.etal.2026b,
       author = {{Cerny}, William and {Bissonette}, Daisy and {Ji}, Alexander P. and {Geha}, Marla and {Chiti}, Anirudh and {Smith}, Simon E.~T. and {Simon}, Joshua D. and {Pace}, Andrew B. and {Kirby}, Evan N. and {Venn}, Kim A. and et al.},
        title = "{No Observational Evidence for Dark Matter Nor a Large Metallicity Spread in the Extreme Milky Way Satellite Ursa Major III/UNIONS 1}",
      journal = {\apjl},
         year = 2026,
        month = mar,
       volume = {999},
       number = {1},
          eid = {L8},
        pages = {L8},
          doi = {10.3847/2041-8213/ae29b8},
archivePrefix = {arXiv},
       eprint = {2510.02431},
 primaryClass = {astro-ph.GA},
       adsurl = {https://scixplorer.org/abs/2026ApJ...999L...8C}
}

@ARTICLE{Iawasawa.etal.2016,
       author = {{Iwasawa}, Masaki and {Tanikawa}, Ataru and {Hosono}, Natsuki and {Nitadori}, Keigo and {Muranushi}, Takayuki and {Makino}, Junichiro},
        title = "{Implementation and performance of FDPS: a framework for developing parallel particle simulation codes}",
      journal = {\pasj},
         year = 2016,
        month = aug,
       volume = {68},
       number = {4},
          eid = {54},
        pages = {54},
          doi = {10.1093/pasj/psw053},
archivePrefix = {arXiv},
       eprint = {1601.03138},
 primaryClass = {astro-ph.IM},
       adsurl = {https://ui.adsabs.harvard.edu/abs/2016PASJ...68...54I}
}

@ARTICLE{Namekata.etal.2018,
       author = {{Namekata}, Daisuke and {Iwasawa}, Masaki and {Nitadori}, Keigo and {Tanikawa}, Ataru and {Muranushi}, Takayuki and {Wang}, Long and {Hosono}, Natsuki and {Nomura}, Kentaro and {Makino}, Junichiro},
        title = "{Fortran interface layer of the framework for developing particle simulator FDPS}",
      journal = {\pasj},
         year = 2018,
        month = aug,
       volume = {70},
       number = {4},
          eid = {70},
        pages = {70},
          doi = {10.1093/pasj/psy062},
archivePrefix = {arXiv},
       eprint = {1804.08935},
 primaryClass = {astro-ph.IM},
       adsurl = {https://ui.adsabs.harvard.edu/abs/2018PASJ...70...70N}
}

@article{Roche.etal.2024,
  author        = {{Roche}, Cian and {Necib}, Lina and {Lin}, Tongyan and
                   {Ou}, Xiaowei and {Nguyen}, Tri},
  title         = {{The Escape Velocity Profile of the Milky Way from
                    \textit{Gaia} DR3}},
  journal       = {\apj},
  year          = {2024},
  volume        = {972},
  number        = {1},
  pages         = {70},
  doi           = {10.3847/1538-4357/ad58d7},
  archivePrefix = {arXiv},
  eprint        = {2402.00108},
  primaryClass  = {astro-ph.GA},
  note          = {Stellar escape velocity profile from 4--11 kpc (Gaia DR3),
                   NFW halo + circular-velocity prior:
                   $M_{200c} = (0.64^{+0.15}_{-0.14})\times10^{12}\,\mathrm{M}_\odot$}
}

@ARTICLE{Kravtsov.Winney.2024,
       author = {{Kravtsov}, Andrey and {Winney}, Sophia},
        title = "{Effect of the Large Magellanic Cloud on the kinematics of Milky Way satellites and virial mass estimate}",
      journal = {The Open Journal of Astrophysics},
         year = 2024,
        month = jun,
       volume = {7},
          eid = {50},
        pages = {50},
          doi = {10.33232/001c.120316},
archivePrefix = {arXiv},
       eprint = {2405.06017},
 primaryClass = {astro-ph.GA},
       adsurl = {https://ui.adsabs.harvard.edu/abs/2024OJAp....7E..50K}
}

@ARTICLE{numpy,
  author  = {Harris, Charles R. and Millman, K. Jarrod and
            van der Walt, Stéfan J and Gommers, Ralf and
            Virtanen, Pauli and Cournapeau, David and
            Wieser, Eric and Taylor, Julian and Berg, Sebastian and
            Smith, Nathaniel J. and Kern, Robert and Picus, Matti and
            Hoyer, Stephan and van Kerkwijk, Marten H. and
            Brett, Matthew and Haldane, Allan and
            Fernández del Río, Jaime and Wiebe, Mark and
            Peterson, Pearu and Gérard-Marchant, Pierre and
            Sheppard, Kevin and Reddy, Tyler and Weckesser, Warren and
            Abbasi, Hameer and Gohlke, Christoph and
            Oliphant, Travis E.},
  title   = {Array programming with {NumPy}},
  journal = {Nature},
  year    = {2020},
  volume  = {585},
  pages   = {357--362},
  doi     = {10.1038/s41586-020-2649-2}
}

@ARTICLE{SciPy,
       author = {{Virtanen}, Pauli and {Gommers}, Ralf and {Oliphant}, Travis E. and {Haberland}, Matt and {Reddy}, Tyler and {Cournapeau}, David and {Burovski}, Evgeni and {Peterson}, Pearu and {Weckesser}, Warren and {Bright}, Jonathan and {van der Walt}, St{\'e}fan J. and {Brett}, Matthew and {Wilson}, Joshua and {Millman}, K. Jarrod and {Mayorov}, Nikolay and {Nelson}, Andrew R.~J. and {Jones}, Eric and {Kern}, Robert and {Larson}, Eric and {Carey}, C.~J. and {Polat}, {\.I}lhan and {Feng}, Yu and {Moore}, Eric W. and {VanderPlas}, Jake and {Laxalde}, Denis and {Perktold}, Josef and {Cimrman}, Robert and {Henriksen}, Ian and {Quintero}, E.~A. and {Harris}, Charles R. and {Archibald}, Anne M. and {Ribeiro}, Ant{\^o}nio H. and {Pedregosa}, Fabian and {van Mulbregt}, Paul and {SciPy 1.0 Contributors}},
        title = "{SciPy 1.0: fundamental algorithms for scientific computing in Python}",
      journal = {Nature Methods},
         year = 2020,
        month = feb,
       volume = {17},
        pages = {261-272},
          doi = {10.1038/s41592-019-0686-2},
       eprint = {1907.10121},
       adsurl = {https://ui.adsabs.harvard.edu/abs/2020NatMe..17..261V},
}

@Article{Matplotlib,
  Author    = {Hunter, J. D.},
  Title     = {Matplotlib: A 2D graphics environment},
  Journal   = {Computing In Science \& Engineering},
  Volume    = {9},
  Number    = {3},
  Pages     = {90--95},
  publisher = {IEEE COMPUTER SOC},
  doi       = {10.1109/MCSE.2007.55},
  year      = 2007
}

@ARTICLE{Bressan.etal.2012,
       author = {{Bressan}, Alessandro and {Marigo}, Paola and {Girardi}, L{\'e}o. and {Salasnich}, Bernardo and {Dal Cero}, Claudia and {Rubele}, Stefano and {Nanni}, Ambra},
        title = "{PARSEC: stellar tracks and isochrones with the PAdova and TRieste Stellar Evolution Code}",
      journal = {\mnras},
         year = 2012,
        month = nov,
       volume = {427},
       number = {1},
        pages = {127-145},
          doi = {10.1111/j.1365-2966.2012.21948.x},
archivePrefix = {arXiv},
       eprint = {1208.4498},
 primaryClass = {astro-ph.SR},
       adsurl = {https://scixplorer.org/abs/2012MNRAS.427..127B}
}

@ARTICLE{Aganze.etal.2026,
       author = {{Aganze}, C. and {Aguilar}, J. and {Ahlen}, S. and {Allende Prieto}, C. and {Armengaud}, E. and {Aviles}, A. and {Bailey}, S. and {Bault}, A. and {Behera}, J. and et al.},
        title = "{DESI DR2 Results III: The Mass of the Milky Way}",
      journal = {arXiv e-prints},
         year = 2026,
        month = nov,
          eid = {arXiv:2611.05518},
        pages = {arXiv:2611.05518},
          doi = {10.48550/arXiv.2611.05518},
archivePrefix = {arXiv},
       eprint = {2611.05518},
 primaryClass = {astro-ph.GA},
       adsurl = {https://scixplorer.org/abs/2026arXiv261105518D}
}

@ARTICLE{Tsiane.etal.2025,
       author = {{Tsiane}, Kabelo and {Mau}, Sidney and {Drlica-Wagner}, Alex and {Carlin}, Jeffrey L. and {Ferguson}, Peter S. and {Bechtol}, Keith and {Nadler}, Ethan O. and {Peter}, Annika H.~G. and {Mao}, Yao-Yuan and {Thornton}, Adam J. and et al.},
        title = "{Predictions for the Detectability of Milky Way Satellite Galaxies and Outer-Halo Star Clusters with the Vera C. Rubin Observatory}",
      journal = {The Open Journal of Astrophysics},
         year = 2025,
        month = jul,
       volume = {8},
          eid = {89},
        pages = {89},
          doi = {10.33232/001c.142072},
archivePrefix = {arXiv},
       eprint = {2504.16203},
 primaryClass = {astro-ph.GA},
       adsurl = {https://scixplorer.org/abs/2025OJAp....8E..89T}
}

@ARTICLE{Ahvazi.etal.2025,
       author = {{Ahvazi}, Niusha and {Pace}, Andrew B. and {Garling}, Christopher T. and {Ou}, Xiaowei and {Kallivayalil}, Nitya and {Torrey}, Paul and {Benson}, Andrew and {Bhowmick}, Aklant and {Torres-Alb{\`a}}, N{\'u}ria and {Garcia}, Alex M. and et al.},
        title = "{The abundance and properties of the lowest luminosity dwarf galaxies around the Milky Way: Insights from Semi-Analytic Models}",
      journal = {arXiv e-prints},
         year = 2025,
        month = nov,
          eid = {arXiv:2511.15808},
        pages = {arXiv:2511.15808},
          doi = {10.48550/arXiv.2511.15808},
archivePrefix = {arXiv},
       eprint = {2511.15808},
 primaryClass = {astro-ph.GA},
       adsurl = {https://scixplorer.org/abs/2025arXiv251115808A}
}

@ARTICLE{Breen.Heggie.2013,
       author = {{Breen}, Philip G. and {Heggie}, Douglas C.},
        title = "{Dynamical evolution of black hole subsystems in idealized star clusters}",
      journal = {\mnras},
         year = 2013,
        month = jul,
       volume = {432},
       number = {4},
        pages = {2779-2797},
          doi = {10.1093/mnras/stt628},
archivePrefix = {arXiv},
       eprint = {1304.3401},
 primaryClass = {astro-ph.GA},
       adsurl = {https://scixplorer.org/abs/2013MNRAS.432.2779B}
}

@ARTICLE{Penarrubia.etal.2008,
       author = {{Pe{\~n}arrubia}, J. and {Navarro}, J.~F. and {McConnachie}, A.~W.},
        title = "{Local group dwarf galaxies in the {\ensuremath{\Lambda}}CDM paradigm}",
      journal = {Astronomische Nachrichten},
         year = 2008,
        month = dec,
       volume = {329},
        pages = {934},
          doi = {10.1002/asna.200811078},
       adsurl = {https://scixplorer.org/abs/2008AN....329..934P}
}

@ARTICLE{Santistevan.etal.2024,
       author = {{Santistevan}, Isaiah B. and {Wetzel}, Andrew and {Tollerud}, Erik and {Sanderson}, Robyn E. and {Moreno}, Jorge and {Patel}, Ekta},
        title = "{Modelling the orbital histories of satellites of Milky Way-mass galaxies: testing static host potentials against cosmological simulations}",
      journal = {\mnras},
         year = 2024,
        month = jan,
       volume = {527},
       number = {3},
        pages = {8841-8864},
          doi = {10.1093/mnras/stad3757},
archivePrefix = {arXiv},
       eprint = {2309.05708},
 primaryClass = {astro-ph.GA},
       adsurl = {https://scixplorer.org/abs/2024MNRAS.527.8841S}
}

@ARTICLE{Cautun.etal.2020,
       author = {{Cautun}, Marius and {Ben{\'\i}tez-Llambay}, Alejandro and {Deason}, Alis J. and {Frenk}, Carlos S. and {Fattahi}, Azadeh and {G{\'o}mez}, Facundo A. and {Grand}, Robert J.~J. and {Oman}, Kyle A. and {Navarro}, Julio F. and {Simpson}, Christine M.},
        title = "{The milky way total mass profile as inferred from Gaia DR2}",
      journal = {\mnras},
         year = 2020,
        month = may,
       volume = {494},
       number = {3},
        pages = {4291-4313},
          doi = {10.1093/mnras/staa1017},
archivePrefix = {arXiv},
       eprint = {1911.04557},
 primaryClass = {astro-ph.GA},
       adsurl = {https://scixplorer.org/abs/2020MNRAS.494.4291C}
}

@ARTICLE{Gieles.etal.2021,
       author = {{Gieles}, Mark and {Erkal}, Denis and {Antonini}, Fabio and {Balbinot}, Eduardo and {Pe{\~n}arrubia}, Jorge},
        title = "{A supra-massive population of stellar-mass black holes in the globular cluster Palomar 5}",
      journal = {Nature Astronomy},
         year = 2021,
        month = jul,
       volume = {5},
        pages = {957-966},
          doi = {10.1038/s41550-021-01392-2},
archivePrefix = {arXiv},
       eprint = {2102.11348},
 primaryClass = {astro-ph.GA},
       adsurl = {https://scixplorer.org/abs/2021NatAs...5..957G}
}

@ARTICLE{Petersen.Penarrubia.2021,
       author = {{Petersen}, Michael S. and {Pe{\~n}arrubia}, Jorge},
        title = "{Detection of the Milky Way reflex motion due to the Large Magellanic Cloud infall}",
      journal = {Nature Astronomy},
         year = 2021,
        month = jan,
       volume = {5},
        pages = {251-255},
          doi = {10.1038/s41550-020-01254-3},
archivePrefix = {arXiv},
       eprint = {2011.10581},
 primaryClass = {astro-ph.GA},
       adsurl = {https://scixplorer.org/abs/2021NatAs...5..251P}
}

@ARTICLE{Erkal.etal.2021,
       author = {{Erkal}, Denis and {Deason}, Alis J. and {Belokurov}, Vasily and {Xue}, Xiang-Xiang and {Koposov}, Sergey E. and {Bird}, Sarah A. and {Liu}, Chao and {Simion}, Iulia T. and {Yang}, Chengqun and {Zhang}, Lan and et al.},
        title = "{Detection of the LMC-induced sloshing of the Galactic halo}",
      journal = {\mnras},
         year = 2021,
        month = sep,
       volume = {506},
       number = {2},
        pages = {2677-2684},
          doi = {10.1093/mnras/stab1828},
archivePrefix = {arXiv},
       eprint = {2010.13789},
 primaryClass = {astro-ph.GA},
       adsurl = {https://scixplorer.org/abs/2021MNRAS.506.2677E}
}

@ARTICLE{Gezari.etal.2022,
       author = {{Gezari}, Suvi and {Bentz}, Misty and {De}, Kishalay and {French}, K. Decker and {Meisner}, Aaron and {Ntampaka}, Michelle and {Jedicke}, Robert and {Patel}, Ekta and {Perley}, Daniel and {Sanderson}, Robyn and et al.},
        title = "{R2-D2: Roman and Rubin -- From Data to Discovery}",
      journal = {arXiv e-prints},
         year = 2022,
        month = feb,
          eid = {arXiv:2202.12311},
        pages = {arXiv:2202.12311},
          doi = {10.48550/arXiv.2202.12311},
archivePrefix = {arXiv},
       eprint = {2202.12311},
 primaryClass = {astro-ph.IM},
       adsurl = {https://scixplorer.org/abs/2022arXiv220212311G}
}

@INPROCEEDINGS{Mutlu_Pakdil.etal.2022,
       author = {{Mutlu-Pakdil}, Burcin and {Sand}, David J. and {Crnojevi{\'c}}, Denija and {Drlica-Wagner}, Alex and {Caldwell}, Nelson and {Guhathakurta}, Puragra and {Seth}, Anil C. and {Simon}, Joshua D. and {Strader}, Jay and {Toloba}, Elisa},
        title = "{Resolved Dwarf Galaxy Searches within {\ensuremath{\sim}}5 Mpc with the Vera Rubin Observatory and Subaru Hyper Suprime-Cam}",
    booktitle = {EAS2022, European Astronomical Society Annual Meeting},
         year = 2022,
        month = jul,
          eid = {124},
        pages = {124},
       adsurl = {https://scixplorer.org/abs/2022eas..conf..124M}
}

@ARTICLE{Navarro.etal.1997,
       author = {{Navarro}, Julio F. and {Frenk}, Carlos S. and {White}, Simon D.~M.},
        title = "{A Universal Density Profile from Hierarchical Clustering}",
      journal = {\apj},
         year = 1997,
        month = dec,
       volume = {490},
       number = {2},
        pages = {493-508},
          doi = {10.1086/304888},
archivePrefix = {arXiv},
       eprint = {astro-ph/9611107},
 primaryClass = {astro-ph},
       adsurl = {https://ui.adsabs.harvard.edu/abs/1997ApJ...490..493N}
}

@ARTICLE{Simon.2019,
       author = {{Simon}, Joshua D.},
        title = "{The Faintest Dwarf Galaxies}",
      journal = {\araa},
         year = 2019,
        month = aug,
       volume = {57},
        pages = {375-415},
          doi = {10.1146/annurev-astro-091918-104453},
archivePrefix = {arXiv},
       eprint = {1901.05465},
 primaryClass = {astro-ph.GA},
       adsurl = {https://ui.adsabs.harvard.edu/abs/2019ARA&A..57..375S}
}

@ARTICLE{Bullock.etal.2017.review,
       author = {{Bullock}, James S. and {Boylan-Kolchin}, Michael},
        title = "{Small-Scale Challenges to the {\ensuremath{\Lambda}}CDM Paradigm}",
      journal = {\araa},
         year = 2017,
        month = aug,
       volume = {55},
       number = {1},
        pages = {343-387},
          doi = {10.1146/annurev-astro-091916-055313},
archivePrefix = {arXiv},
       eprint = {1707.04256},
 primaryClass = {astro-ph.CO},
       adsurl = {https://ui.adsabs.harvard.edu/abs/2017ARA&A..55..343B}
}

@ARTICLE{astropy,
       author = {{Astropy Collaboration} and {Robitaille}, Thomas P. and {Tollerud}, Erik J. and {Greenfield}, Perry and {Droettboom}, Michael and {Bray}, Erik and {Aldcroft}, Tom and {Davis}, Matt and {Ginsburg}, Adam and {Price-Whelan}, Adrian M. and {Kerzendorf}, Wolfgang E. and {Conley}, Alexander and {Crighton}, Neil and {Barbary}, Kyle and {Muna}, Demitri and {Ferguson}, Henry and {Grollier}, Fr{\'e}d{\'e}ric and {Parikh}, Madhura M. and {Nair}, Prasanth H. and {G{\"u}nther}, Hans M. and {Deil}, Christoph and {Woillez}, Julien and {Conseil}, Simon and {Kramer}, Roban and {Turner}, James E.~H. and {Singer}, Leo and {Fox}, Ryan and {Weaver}, Benjamin A. and {Zabalza}, Victor and {Edwards}, Zachary I. and {Azalee Bostroem}, K. and {Burke}, D.~J. and {Casey}, Andrew R. and {Crawford}, Steven M. and {Dencheva}, Nadia and {Ely}, Justin and {Jenness}, Tim and {Labrie}, Kathleen and {Lim}, Pey Lian and {Pierfederici}, Francesco and {Pontzen}, Andrew and {Ptak}, Andy and {Refsdal}, Brian and {Servillat}, Mathieu and {Streicher}, Ole},
        title = "{Astropy: A community Python package for astronomy}",
      journal = {\aap},
         year = 2013,
        month = oct,
       volume = {558},
          eid = {A33},
        pages = {A33},
          doi = {10.1051/0004-6361/201322068},
archivePrefix = {arXiv},
       eprint = {1307.6212},
 primaryClass = {astro-ph.IM},
       adsurl = {https://ui.adsabs.harvard.edu/abs/2013A&A...558A..33A}
}

@ARTICLE{Kallivayalil.etal.2013,
       author = {{Kallivayalil}, Nitya and {van der Marel}, Roeland P. and {Besla}, Gurtina and {Anderson}, Jay and {Alcock}, Charles},
        title = "{Third-epoch Magellanic Cloud Proper Motions. I. Hubble Space Telescope/WFC3 Data and Orbit Implications}",
      journal = {\apj},
         year = 2013,
        month = feb,
       volume = {764},
       number = {2},
          eid = {161},
        pages = {161},
          doi = {10.1088/0004-637X/764/2/161},
archivePrefix = {arXiv},
       eprint = {1301.0832},
 primaryClass = {astro-ph.CO},
       adsurl = {https://ui.adsabs.harvard.edu/abs/2013ApJ...764..161K}
}

@ARTICLE{Manwadkar.Kravtsov.2022,
       author = {{Manwadkar}, Viraj and {Kravtsov}, Andrey V.},
        title = "{Forward-modelling the luminosity, distance, and size distributions of the Milky Way satellites}",
      journal = {\mnras},
         year = 2022,
        month = nov,
       volume = {516},
       number = {3},
        pages = {3944-3971},
          doi = {10.1093/mnras/stac2452},
archivePrefix = {arXiv},
       eprint = {2112.04511},
 primaryClass = {astro-ph.GA},
       adsurl = {https://ui.adsabs.harvard.edu/abs/2022MNRAS.516.3944M}
}

@ARTICLE{astropy.2018,
       author = {{Astropy Collaboration} and {Price-Whelan}, A.~M. and {Sip{\H o}cz}, B.~M. and {G{\"u}nther}, H.~M. and {Lim}, P.~L. and {Crawford}, S.~M. and {Conseil}, S. and {Shupe}, D.~L. and {Craig}, M.~W. and {Dencheva}, N. and et al.},
        title = "{The Astropy Project: Building an Open-science Project and Status of the v2.0 Core Package}",
      journal = {\aj},
         year = 2018,
        month = sep,
       volume = {156},
       number = {3},
          eid = {123},
        pages = {123},
          doi = {10.3847/1538-3881/aabc4f},
       adsurl = {https://ui.adsabs.harvard.edu/abs/2018AJ....156..123A},
}

@ARTICLE{astropy.2022,
       author = {{Astropy Collaboration} and {Price-Whelan}, Adrian M. and {Lim}, Pey Lian and {Earl}, Nicholas and {Starkman}, Nathaniel and {Bradley}, Larry and {Shupe}, David L. and {Patil}, Aarya A. and {Corrales}, Lia and {Brasseur}, C.~E. and et al.},
        title = "{The Astropy Project: Sustaining and Growing a Community-oriented Open-source Project and the Latest Major Release (v5.0) of the Core Package}",
      journal = {\apj},
         year = 2022,
        month = aug,
       volume = {935},
       number = {2},
          eid = {167},
        pages = {167},
          doi = {10.3847/1538-4357/ac7c74},
       adsurl = {https://ui.adsabs.harvard.edu/abs/2022ApJ...935..167A},
}

@ARTICLE{Kulkarni.etal.1993,
       author = {{Kulkarni}, S.~R. and {Hut}, Piet and {McMillan}, Steve},
        title = "{Stellar black holes in globular clusters}",
      journal = {\nat},
         year = 1993,
        month = jul,
       volume = {364},
       number = {6436},
        pages = {421-423},
          doi = {10.1038/364421a0},
       adsurl = {https://scixplorer.org/abs/1993Natur.364..421K}
}

@ARTICLE{Sigurdsson.Hernquist.1993,
       author = {{Sigurdsson}, Steinn and {Hernquist}, Lars},
        title = "{Primordial black holes in globular clusters}",
      journal = {\nat},
         year = 1993,
        month = jul,
       volume = {364},
       number = {6436},
        pages = {423-425},
          doi = {10.1038/364423a0},
       adsurl = {https://scixplorer.org/abs/1993Natur.364..423S}
}

@ARTICLE{Pavlik.etal.2018,
       author = {{Pavl{\'\i}k}, V{\'a}clav and {Je{\v{r}}{\'a}bkov{\'a}}, Tereza and {Kroupa}, Pavel and {Baumgardt}, Holger},
        title = "{The black hole retention fraction in star clusters}",
      journal = {\aap},
         year = 2018,
        month = sep,
       volume = {617},
          eid = {A69},
        pages = {A69},
          doi = {10.1051/0004-6361/201832919},
archivePrefix = {arXiv},
       eprint = {1806.05192},
 primaryClass = {astro-ph.GA},
       adsurl = {https://scixplorer.org/abs/2018A&A...617A..69P}
}

@ARTICLE{Kremer.etal.2019,
       author = {{Kremer}, Kyle and {Chatterjee}, Sourav and {Ye}, Claire S. and {Rodriguez}, Carl L. and {Rasio}, Frederic A.},
        title = "{How Initial Size Governs Core Collapse in Globular Clusters}",
      journal = {\apj},
         year = 2019,
        month = jan,
       volume = {871},
       number = {1},
          eid = {38},
        pages = {38},
          doi = {10.3847/1538-4357/aaf646},
archivePrefix = {arXiv},
       eprint = {1808.02204},
 primaryClass = {astro-ph.GA},
       adsurl = {https://scixplorer.org/abs/2019ApJ...871...38K}
}

@ARTICLE{Kremer.etal.2020,
       author = {{Kremer}, Kyle and {Ye}, Claire S. and {Rui}, Nicholas Z. and {Weatherford}, Newlin C. and {Chatterjee}, Sourav and {Fragione}, Giacomo and {Rodriguez}, Carl L. and {Spera}, Mario and {Rasio}, Frederic A.},
        title = "{Modeling Dense Star Clusters in the Milky Way and Beyond with the CMC Cluster Catalog}",
      journal = {\apjs},
         year = 2020,
        month = apr,
       volume = {247},
       number = {2},
          eid = {48},
        pages = {48},
          doi = {10.3847/1538-4365/ab7919},
archivePrefix = {arXiv},
       eprint = {1911.00018},
 primaryClass = {astro-ph.HE},
       adsurl = {https://scixplorer.org/abs/2020ApJS..247...48K}
}

@ARTICLE{Chandra.Dalal.2026,
       author = {{Chandra}, Vedant and {Dalal}, Neal},
        title = "{No Stream in Gaia DR4: Evidence that Ursa Major III/UNIONS 1 Is a Galaxy}",
      journal = {arXiv e-prints},
         year = 2026,
        month = dec,
          eid = {arXiv:2612.18714},
        pages = {arXiv:2612.18714},
archivePrefix = {arXiv},
       eprint = {2612.18714},
 primaryClass = {astro-ph.GA},
       adsurl = {https://scixplorer.org/abs/2026arXiv261218714C}
}

\end{document}